\documentclass[11pt,letterpaper]{article}
\usepackage[margin=1in]{geometry}
\usepackage[T1]{fontenc}
\usepackage[utf8]{inputenc}
\usepackage{lmodern}
\usepackage{microtype}
\usepackage{textcomp}
\usepackage{graphicx}
\usepackage{amsmath,amssymb}
\usepackage{booktabs}
\usepackage{longtable,tabularx}
\usepackage{float}
\usepackage{subfig}
\usepackage[section]{placeins}
\usepackage[numbers,sort&compress]{natbib}
\usepackage[hidelinks]{hyperref}
\title{Multi-Fidelity Fluid-Thermal-Structural Assessment of Heat-Pipe-Cooled Hypersonic Leading Edges}
\author{Nishchal Poudel and Kourosh Shoele\\[3pt]
\small FAMU-FSU College of Engineering, Florida State University,\\
\small Tallahassee, FL 32310, USA}
\date{}

\begin{document}

\maketitle

\begin{abstract}
Hypersonic leading edges are exposed to severe localized aeroheating that induces large thermal gradients, elevated thermomechanical stresses, and potential loss of structural integrity. Assessing heat-pipe cooling for these configurations is challenging because the external aerothermal loading, internal two-phase heat transport, and structural response interact across different physical scales. To address this challenge, we present a unified fluid-thermal-structural methodology for evaluating heat-pipe-cooled hypersonic leading-edge concepts. A one-dimensional analytical wedge heat-pipe model is first used to screen combinations of geometry and wall, wick, and working-fluid properties across Mach number and altitude. Selected configurations are then examined using a coupling framework that couples a compressible flow solver and a finite-element thermoelastic solver with a proper orthogonal decomposition (POD)-based heat-pipe model. The heat-pipe response is updated from the wall-temperature distribution, while structural displacement is evaluated without updating the flow mesh. At Mach~7, heat-pipe integration reduces the peak leading-edge temperature by approximately $185~\mathrm{K}$ and raises the downstream wall temperature by about $140~\mathrm{K}$ relative to the matched baseline, producing a substantially flatter temperature profile. Increasing the body and heat-pipe length improves heat redistribution and lowers the maximum wall temperature, but also increases structural displacement. Angle of attack increases thermal asymmetry and transverse deformation. The quasi-steady heat-pipe model predicts its largest vapor-Mach indicators shortly after the prescribed activation threshold is crossed, highlighting a condition that warrants further transient assessment. Capillary-pressure trends further distinguish the operating states across different flight conditions and heat pipe geometries. For the nominal Mach~7 configuration, the redistributed wall-temperature profile reduces the peak skin-friction coefficient by approximately $3.2\%$, while the integrated wetted-wall drag decreases by only $0.16\%$. This workflow provides a practical multi-fidelity path from rapid feasibility screening to higher-fidelity coupled assessment of heat-pipe-cooled leading-edge concepts.
\end{abstract}

\section{Introduction}
Hypersonic vehicles encounter extreme aerothermal environments that impose severe stresses on structural materials. The combination of high convective heat flux, aerodynamic pressure, and thermal gradients presents complex design challenges that have constrained the development of reliable, reusable hypersonic systems. Aerothermal heating generally increases with flight speed and atmospheric density and is especially intense near leading-edge stagnation regions. For example, the convective heat flux at a sharp leading edge can reach the order of $1~\mathrm{MW/m^2}$ under hypersonic flight conditions \cite{anderson1989hypersonic,kasen2013thermal}. During sustained hypersonic flight, localized heating can produce large temperature gradients and thermal stresses. Depending on the material, structural constraints, and exposure history, these stresses may cause yielding, distortion, or loss of structural integrity. The loss of Space Shuttle Columbia in 2003 illustrates the consequences of damage to a leading-edge thermal protection system wherein a breach in the reinforced carbon--carbon (RCC) panel allowed hot gases to enter the wing during re-entry, leading to failure of the underlying structure \cite{gehman2003columbia,walker2009columbia}. A thermal protection system (TPS) is therefore required to manage leading-edge heat loads during sustained hypersonic flight.

Several approaches have been developed for thermal protection. Ablative materials, used on vehicles such as Apollo, Orion, and the Mars Science Laboratory entry system, absorb and dissipate heat through processes that include pyrolysis, charring, and surface recession \cite{laub2004thermal,tran1997phenolic}. Although effective for severe entry environments, ablation consumes material and changes the surface geometry, presenting challenges for reusable leading edges and precision inlet shapes. Reusable hot structures, such as Space Shuttle RCC \cite{curry1982space}, X-43A coated C/C \cite{glass1999fabrication}, and metallic super-alloys, reradiate from high-emissivity surfaces.  Their reuse and temperature limits depend on the material, oxidation protection, impact resistance, and operating environment \cite{opeka2004oxidation}. Other methods, such as insulating tiles, transpiration films, and active coolant loops, have been tested on small patches. However, they all add mass, complexity, or failure modes that erode the payload–range budget of air-breathing cruise vehicles \cite{van2004hypersonic}.

Heat pipes offer a complementary approach to thermal protection by redistributing heat from the leading-edge tip to a larger surface area. In an alkali-metal heat pipe, the working fluid evaporates in the heated region and travels as vapor toward cooler sections, where it condenses and releases heat. Capillary forces in the wick return the liquid toward the evaporator \cite{peterson1994introduction,faghri1995heat,faghri2012review}. The redistributed heat can then be rejected from the outer surface through radiation and convection. The phase-change cycle can provide an effective axial thermal conductance much greater than that of the wall material alone, enabling heat to be redistributed within the leading-edge structure. Reviews of high-heat-flux removal and boiling or condensation modeling establish the broader transport and phase-change context for wick-limited devices~\cite{ebadian2011review,kharangate2017review}. The heat pipe concept was assessed in early feasibility studies by \citeauthor{silverstein1971feasibility}~\cite{silverstein1971feasibility}, who showed that heat-pipe cooling could limit leading-edge temperatures of hypersonic cruise aircraft. NASA subsequently investigated a sodium-filled, Hastelloy-X heat-pipe-cooled leading-edge model under radiant heating and Mach~7 aerothermal loading \cite{camarda1977analysis,camarda1978aerothermal,camarda1981design}. The tests demonstrated substantial redistribution of heat away from the stagnation region and a more uniform leading-edge temperature under the conditions examined. Subsequent studies explored additional high-temperature heat-pipe concepts, including refractory-metal heat pipes embedded in carbon--carbon structures \cite{clark1988design,glass1999fabrication}. Their development also highlighted challenges in fabrication, material compatibility, and integration into sharp leading-edge geometries.

Recent advances in open-cell metal foams, laser additive manufacturing, and high-temperature alkali-metal compatibility have renewed interest in sharp heat-pipe-cooled leading edges that preserve scramjet aerodynamics while promising multi-mission reusability \cite{kasen2008heat,steeves2009feasibility}. A comprehensive analytical design methodology was developed by \citeauthor{kasen2013thermal}\cite{kasen2013thermal} to evaluate how case thickness, condenser length, and operating limits affect maximum tip temperature, isothermal operating temperature, and thermally induced stress. In parallel, \citeauthor{liu2016numerical}\cite{liu2016numerical} developed a three-dimensional numerical model for a platelet heat-pipe-cooled leading edge that resolved the coupled temperature, pressure, and vapor/liquid behavior inside the pipe and demonstrated nearly isothermal surface behavior for Mach~8-class conditions. A subsequent thermal--structural study of the platelet concept examined different wall and working-fluid combinations and considered potential failure conditions \cite{hongpeng2016thermal}. More recently \citeauthor{fusaro2022liquid}\cite{fusaro2022liquid}  embedded liquid-metal heat pipe sizing within a multi-fidelity Mach~8 air-intake design study and emphasized the importance of mission-level thermal environments, material compatibility, and operating-limit checks. These studies established important approaches for heat-pipe screening and leading-edge design. Nevertheless, a remaining question remains regarding how a spatially varying heat-pipe response changes as the external aerothermal loading and the thermoelastic wall temperature evolve together.

There are comparatively fewer studies that address the broader fluid-thermal-structural coupling problem relevant to hypersonic leading edges and actively cooled structures. \citeauthor{chen2018coupled}\cite{chen2018coupled} developed a time-adaptive coupled framework for hypersonic cylindrical leading edges and showed that aeroheating duration, trajectory, and shock interference can materially alter the thermo-mechanical response. \citeauthor{gopinath2022fluid}\cite{gopinath2022fluid} reported a three-dimensional fluid-thermo-structural analysis of an actively cooled scramjet combustor panel, highlighting the strong interaction between cooling strategy, transient thermal gradients, and structural deformation. More recently, \citeauthor{horing2024fully}\cite{horing2024fully} applied two-way coupled CFD/FEM analysis to a scramjet inlet to assess the effects of active cooling on panel temperature, deformation, and performance by prescribing an internal cooling temperature. These studies capture important aspects of coupled aerothermal and structural response. Their cooling representations, however, do not provide a spatially distributed heat-pipe response with the associated liquid-return and vapor-flow operating indicators considered here.

Assessing a heat-pipe-cooled leading edge requires a description of the external aerothermal loading, the redistribution of heat within the pipe, and the resulting structural response. Capturing their interaction within a design workflow remains challenging because of the different physical scales and computational costs involved. In the present work, the methodology is organized in two stages. First, a standalone analytical wedge heat-pipe model is used to screen heat-pipe length, wall thickness, and selected wall, wick, and working-fluid properties across Mach number and altitude. Selected configurations are then examined with a partitioned fluid--thermal--structural interaction (FTSI) framework coupled to a reduced-order heat-pipe model. The heat-pipe representation is derived from the analytical wedge formulation of \citeauthor{kasen2008heat} \cite{kasen2008heat}, which accounts for conduction through the wall and wick, evaporation and condensation, compressible vapor transport, and capillary liquid return.

The distinguishing contribution of the present study is the incorporation of a temperature-driven, spatially distributed heat-pipe response into a coupled aerothermal--thermoelastic framework, rather than prescribing the internal cooling temperature or heat flux. Building on the analytical wedge heat-pipe model \cite{kasen2013thermal}, we develop a reduced-order representation that uses Legendre coefficients of the wall-temperature distribution to predict a spatially distributed heat flux and indicators of capillary and vapor-flow operation. The heat-pipe load is updated during the thermoelastic calculation, while the updated wall temperature feeds back to the external flow and changes the aerodynamic heating. The resulting deformation is evaluated on the solid, but is not returned to the flow solver. Together with the analytical feasibility maps, this state-dependent closure connects rapid design screening to an assessment of temperature redistribution, structural stress and deformation, and the aerodynamic response to the modified wall-temperature profile.

The resulting framework is applied to matched baseline and heat-pipe-cooled configurations at Mach~5 and Mach~7 to examine the associated temperature redistribution and structural response. Variations in body and heat-pipe length, solid tip standoff, and angle of attack then show how geometry and off-design loading affect temperature, transported heat, deformation, stress, and the predicted operating indicators. Separate aerodynamic comparisons assess the response to the redistributed wall-temperature profiles. Together, these assessments support design selection based on the combined thermal, structural, and operating response rather than peak-temperature reduction alone.

The remainder of this paper is organized as follows. Section~\ref{sec:multi-fidelity} introduces the multi-fidelity framework used in this study. Section~\ref{sec:ftsi_framework} summarizes the coupled FTSI formulation. Section~\ref{sec:heatpipe} presents the steady heat pipe model, the analytical design-screening workflow, and the reduced-order implementation used in the coupled simulations. Section~\ref{sec:results} presents the principal results, including design-map interpretation, comparison of temperature and stress fields between heat pipe and baseline configurations, off-design operating behavior, and aerodynamic effects associated with temperature redistribution. Finally, Sec.~\ref{sec:conclusion} summarizes the main findings and outlines next steps toward a broader design study.

\section{Multi-Fidelity Framework}
\label{sec:multi-fidelity}
The design of a heat-pipe-cooled leading edge requires estimates of the external aerothermal loading, the resulting temperature distribution, and the operating limits of the heat pipe. Analytical models provide an efficient means of evaluating these quantities over a broad range of flight conditions, geometries, and material combinations. However, those models generally simplify FTSI coupling and therefore do not fully capture the real complex coupled physics. As an example, changes in wall temperature can alter the external aerothermal loading, while thermal gradients and pressure loads produce structural stresses and deformation. If the deformation is sufficiently large, it may also modify the flow field and the resulting loads. Evaluating these interactions with coupled simulations is more computationally demanding, making a broad sweep of flight conditions and design parameters impractical.

\begin{figure}[!htbp]
    \centering
    \includegraphics[width=0.98\linewidth]{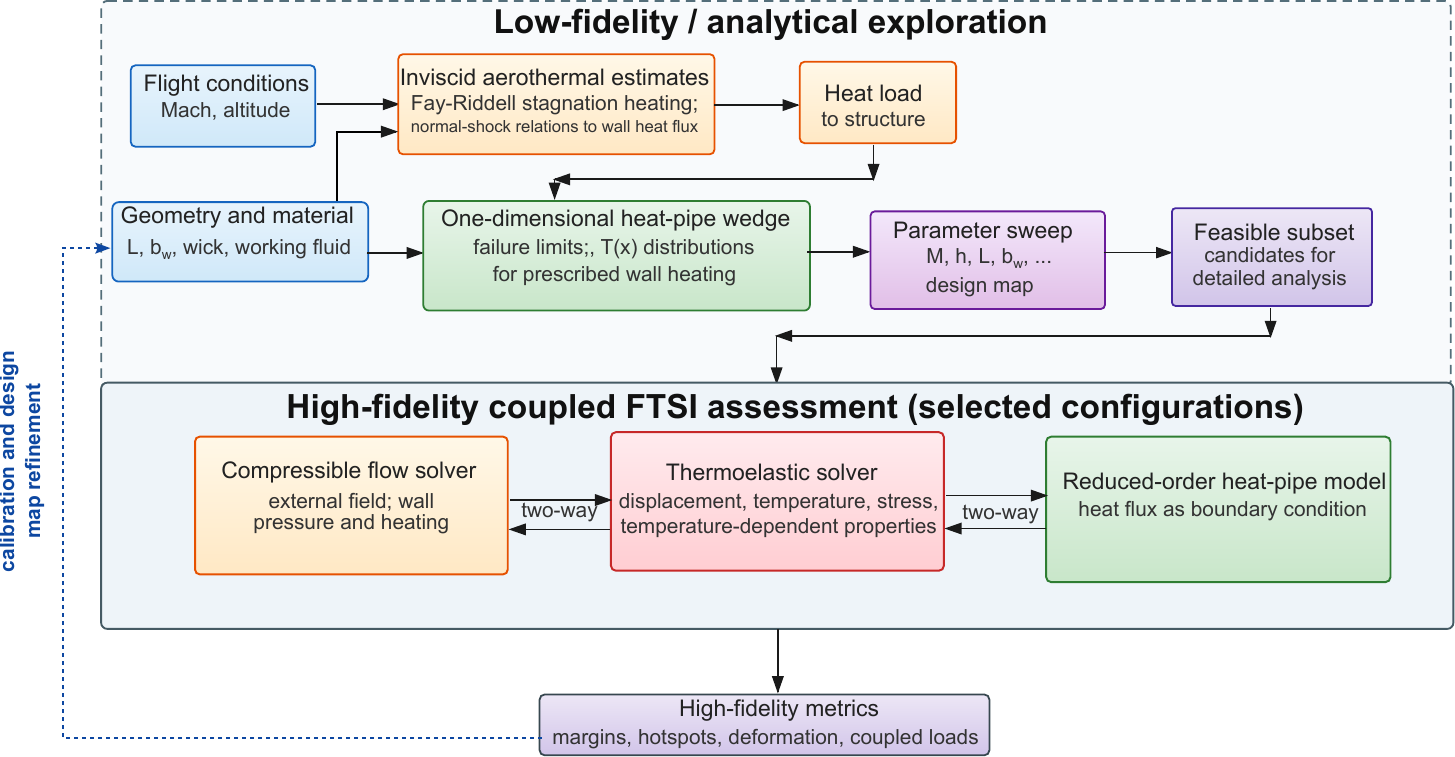}
    \caption{Multi-fidelity framework for assessing a heat-pipe-cooled hypersonic leading edge. An analytical screen identifies design and flight-condition combinations that satisfy prescribed operating criteria. Representative configurations are then examined using a partitioned fluid--thermal--structural framework coupled to a reduced-order heat-pipe model.}
    \label{Fig1}
\end{figure}

The framework that is proposed here and shown in Fig.~\ref{Fig1} addresses this challenge in two stages. An analytical screening stage first identifies the conditions and design combinations that satisfy the prescribed operating criteria. Representative configurations are then examined using coupled fluid--thermal--structural simulations. For each flight condition and leading-edge geometry, the screening model estimates the post-shock edge state using normal-shock relations and evaluates the stagnation-region heat flux using a Fay--Riddell-type correlation \cite{anderson1989hypersonic}. An assumed spatial distribution is then used to extend the heating estimate along the leading-edge surface. The estimated heating is supplied to a one-dimensional wedge heat-pipe model \cite{kasen2013thermal}, which predicts the steady temperature distribution and internal operating conditions. Each design is then assessed against the prescribed thermal, capillary, vapor-flow, and stress criteria to identify the combinations accepted by the screening model.

In the second stage, representative configurations are examined using a partitioned framework consisting of a finite-volume compressible-flow solver, a finite-element thermoelastic solver, and a reduced-order heat-pipe model. The updated wall temperature is passed to the flow solver, which returns the aerodynamic heat flux and pressure applied to the solid. Structural stresses and deformation are then evaluated, while the flow is computed on the undeformed geometry. To accelerate the simulations, the wall-temperature distribution is represented by Legendre coefficients, while proper orthogonal decomposition is used to reconstruct the heat-flux response.

The coupled calculations provide temperature, stress, and deformation fields, together with estimates of heat-pipe operating indicators for the configurations examined. These results complement the analytical maps by showing how temperature redistribution and structural response depend on the coupled aerothermal environment. The individual models and their implementation are described in the following sections.

\section{FTSI Framework}
\label{sec:ftsi_framework}
The leading edge is analyzed using a loosely coupled, partitioned fluid--thermal--structural interaction (FTSI) framework. At each coupling step, the current wall-temperature distribution is transferred to the flow solver, which returns the aerodynamic heat flux and wall pressure. After accounting for surface radiation, the heat flux is applied to the thermoelastic solid, while the pressure is assembled as an inward surface load. A reduced-order heat-pipe model provides an additional heat load that is updated from the solid temperature during the structural substeps.

\begin{figure}[!htbp]
  \centering
  \includegraphics[width=\textwidth]{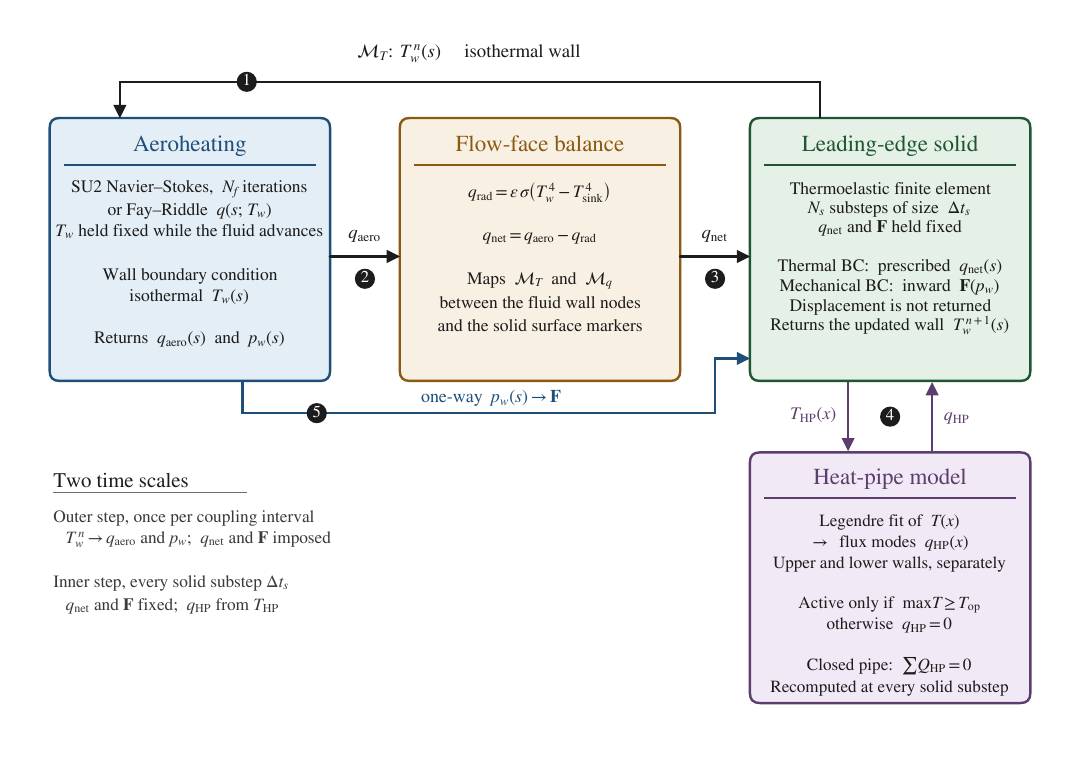}
    \caption{Partitioned coupling over one interval $\Delta t_c$. Wall temperature is transferred to the flow solver, and aerodynamic heat flux and pressure are returned to the solid. The heat-pipe load is updated during the solid substeps, while the aerodynamic and radiative loads are held fixed over the coupling interval.}
      \label{Fig2}
\end{figure}

The updated wall temperature is returned to the flow solver at the next coupling step. Structural stress and deformation are evaluated, but the displacement is not returned to the flow solver and the fluid mesh remains fixed. Fig.~\ref{Fig2} summarizes the quantities exchanged during one coupling interval.

Let $\Delta t_c$ be the coupling interval and $\Delta t_s$ the solid time step, with $N_s=\Delta t_c/\Delta t_s$ solid substeps. One coupling step $n\to n+1$ includes the following steps:
\begin{enumerate}
    \item Map $T_w^n$ from the solid surface markers to the fluid wall and impose the mapped temperature distribution as the wall thermal boundary condition.
    \item Starting from the preceding flow field, advance the Navier--Stokes solution for $N_f=500$ pseudo-time iterations with $T_w^n$ held fixed. Extract the aerodynamic heat flux $q_\mathrm{aero}$ and wall pressure $p_w$.
    \item Transfer $q_\mathrm{aero}$ and $p_w$ to the solid surface markers. Subtract the radiative heat flux from $q_\mathrm{aero}$ and assemble the resulting thermal load. The mapped pressure is used to assemble the inward nodal force.
    \item For each of the $N_s$ solid substeps, evaluate the heat-pipe load $q_\mathrm{HP}$ from the current pipe-wall temperature and advance the thermoelastic solid by $\Delta t_s$. The aerodynamic heat flux, radiation evaluated at $T_w^n$, and pressure load are held fixed during these substeps.
    \item Extract the updated surface temperature $T_w^{n+1}$ for the next fluid--solid exchange.
\end{enumerate}

The flow calculation is initialized from a cold-wall shock solution with $T_w=T_\infty=226.5\,\mathrm{K}$. Each subsequent fluid call restarts from the flow field obtained at the preceding coupling step. The time reported in the coupled histories is the physical time advanced by the solid solver; the fluid iterations are performed in pseudo-time.

The coupled march is stopped when, over $100$ coupling intervals, the mean wall-temperature rate is below $2\,\mathrm{K\,s^{-1}}$ and the maximum rate is below $3\,\mathrm{K\,s^{-1}}$.

\begin{figure}[!htbp]
    \centering
    \includegraphics[width=0.9\linewidth]{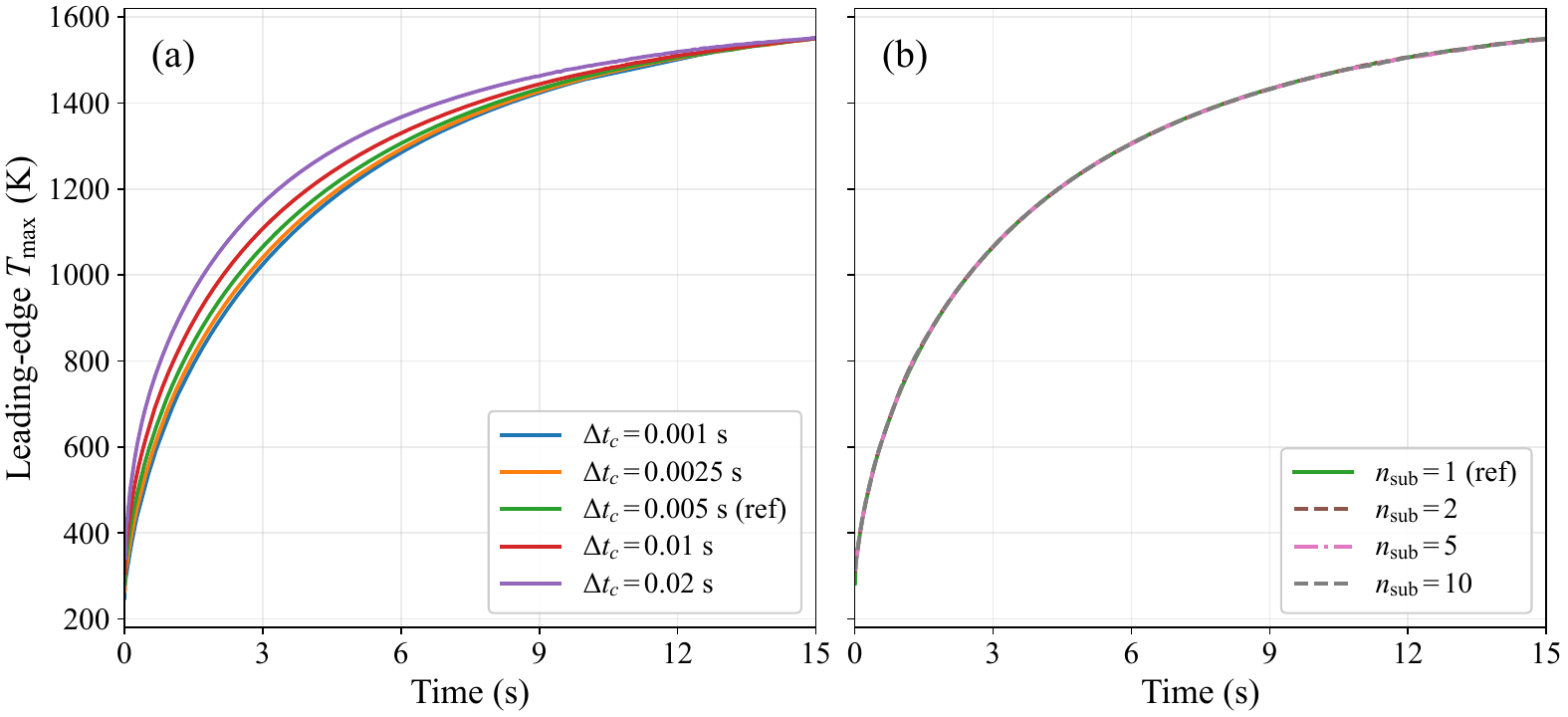}
    \caption{Sensitivity of the leading-edge temperature history to temporal discretization for the Mach~7 baseline case without a heat pipe: (a) variation of the coupling interval using one solid step per exchange; and (b) variation of the number of solid substeps at fixed $\Delta t_c=0.005\,\mathrm{s}$.}
    \label{Fig3}
\end{figure}

The sensitivity to the coupling interval and solid subcycling was examined for the Mach~7 baseline configuration without a heat pipe over a $15\,\mathrm{s}$ window (Fig.~\ref{Fig3}). The coupling interval was varied over $\Delta t_c\in\{1,2.5,5,10,20\}\times10^{-3}\,\mathrm{s}$ using one solid step per exchange. In a second comparison, the number of solid substeps was varied at fixed $\Delta t_c=5\times10^{-3}\,\mathrm{s}$.

Larger coupling intervals accelerated the initial temperature rise. At $10\,\mathrm{s}$, the leading-edge temperatures were $1455$, $1462$, and $1485\,\mathrm{K}$ for coupling intervals of $0.001$, $0.005$, and $0.02\,\mathrm{s}$, respectively. At $15\,\mathrm{s}$, the reference interval agreed with the finer intervals within $1\,\mathrm{K}$ at the tip and approximately $1\,\mathrm{K}$ in wall-mean temperature. The coarsest interval retained a $23\,\mathrm{K}$ difference in wall-mean temperature and a $2.8\%$ discrepancy in the wall-temperature $L_2$ norm. Changing the number of solid substeps altered the tip temperature by less than $1\,\mathrm{K}$ and the wall-temperature field by approximately $0.1\%$ or less.

Based on this comparison, the simulations use $\Delta t_c=5\times10^{-3}\,\mathrm{s}$ and $N_s=5$ solid substeps, each of duration $\Delta t_s=1\times10^{-3}\,\mathrm{s}$.

The upper ($y\geq0$) and lower ($y\leq0$) surfaces are represented as separate closed heat pipes. Each surface has its own wall-temperature fit, vapor state, and liquid-return calculation. The heat-pipe flux is defined as positive when heat leaves the solid and enters the pipe. It is therefore positive in the evaporator and negative where the pipe returns heat to the solid. Before assembling the nodal load, the finite-element-length-weighted mean flux is removed from each modeled pipe surface. With the nodal assembly in Eq.~\eqref{eq:peq}, the resulting heat-pipe load sums to zero on each surface.

\subsection{Compressible Flow Solver}
The external flow is modeled using the two-dimensional, laminar compressible Navier--Stokes equations in dimensional form and solved with SU2~\cite{economon2016su2}. The geometry is planar, and no turbulence model is used. The conservative variables are $\mathbf{U}=(\rho,\rho u,\rho v,\rho E)^{\mathsf T}$. In conservation form, the equations are
\begin{equation}
  \frac{\partial\mathbf{U}}{\partial t}
  + \frac{\partial\mathbf{F}}{\partial x}
  + \frac{\partial\mathbf{G}}{\partial y}
  =
  \frac{\partial\mathbf{F}_v}{\partial x}
  + \frac{\partial\mathbf{G}_v}{\partial y}.
  \label{eq:ns}
\end{equation}
For the coupled calculations, the flow is treated as quasi-steady at each prescribed wall-temperature state. Here, the time derivative in Eq.~\eqref{eq:ns} is advanced in pseudo-time to relax the discrete flow solution. The inviscid fluxes and the viscous fluxes are
\begin{equation}
  \mathbf{F}
  =
  \begin{pmatrix}
    \rho u \\
    \rho u^2+p \\
    \rho u v \\
    \rho u H
  \end{pmatrix},
  \quad
  \mathbf{G}
  =
  \begin{pmatrix}
    \rho v \\
    \rho u v \\
    \rho v^2+p \\
    \rho v H
  \end{pmatrix},
  \label{eq:inviscid}
\end{equation}
\begin{equation}
  \mathbf{F}_v
  =
  \begin{pmatrix}
    0 \\
    \tau_{xx} \\
    \tau_{xy} \\
    u\tau_{xx}+v\tau_{xy}-q_x
  \end{pmatrix},
  \quad
  \mathbf{G}_v
  =
  \begin{pmatrix}
    0 \\
    \tau_{yx} \\
    \tau_{yy} \\
    u\tau_{yx}+v\tau_{yy}-q_y
  \end{pmatrix}.
  \label{eq:viscous}
\end{equation}
The total energy and total enthalpy per unit mass are $E=e+|\mathbf{u}|^2/2$ and $H=E+p/\rho$. Air is a perfect gas,
\begin{equation}
  p=\rho R T,
  \qquad
  e=\frac{p}{(\gamma-1)\rho},
  \label{eq:eos}
\end{equation}
with $\gamma=1.4$ and $R=287.86\,\mathrm{J\,kg^{-1}K^{-1}}$. The viscous stress uses Stokes' hypothesis,
\begin{equation}
  \tau_{ij}
  = \mu\left(
      \frac{\partial u_i}{\partial x_j}
      + \frac{\partial u_j}{\partial x_i}
    \right)
    - \frac{2}{3}\mu\,\frac{\partial u_k}{\partial x_k}\,\delta_{ij},
  \label{eq:stress}
\end{equation}
The conductive heat flux follows Fourier's law, $\mathbf{q}=-\kappa\nabla T$, with
\begin{equation}
  \kappa = \frac{\mu\, c_p}{\mathrm{Pr}},
  \qquad
  \mathrm{Pr}=0.72,
  \qquad
  c_p=\frac{\gamma R}{\gamma-1}.
  \label{eq:pr}
\end{equation}
Viscosity follows Sutherland's law~\cite{sutherland1893lii},
\begin{equation}
  \mu(T)
  = \mu_{\mathrm{ref}}
    \left(\frac{T}{T_{\mathrm{ref}}}\right)^{3/2}
    \frac{T_{\mathrm{ref}}+S}{T+S},
  \label{eq:sutherland}
\end{equation}
with $\mu_{\mathrm{ref}}=1.716\times 10^{-5}\,\mathrm{kg\,m^{-1}s^{-1}}$, $T_{\mathrm{ref}}=273.15\,\mathrm{K}$ and $S=110.4\,\mathrm{K}$.

The freestream state is specified from the Mach number and atmospheric conditions at the selected altitude. For the Mach~7 case at $30\,\mathrm{km}$, $M_\infty=6.997$, $T_\infty=226.5\,\mathrm{K}$, and $p_\infty=1197\,\mathrm{Pa}$. The Reynolds number based on the leading-edge diameter $D=6\,\mathrm{mm}$ is $\mathrm{Re}_D=1.577\times10^4$.

A no-slip condition and the mapped wall-temperature distribution $T_w(s)$ are imposed on the solid surface. The wall temperature is held fixed during each fluid relaxation call. Freestream conditions are imposed at the far field, and the outlet pressure is set to $p_\infty$. The flow equations are relaxed in pseudo-time at the frozen wall-temperature state.

The coupled solutions assume a laminar and calorically perfect gas, with the constant $\gamma$, Prandtl number, and Sutherland viscosity stated above. The Mach-altitude screening relies on this same perfect-gas heating estimate, neglecting turbulent heating and high-temperature real-gas effects such as dissociation and vibrational excitation. Consequently, identifying a feasible point within this parameter space does not imply that the underlying laminar, perfect-gas assumption remains physically valid at that specific flight condition. Modeling high-temperature real-gas effects and the transition to turbulence remain outside the scope of the current study. These limitations are particularly relevant when interpreting the broader Mach--altitude maps.

The external flow is treated as quasi-steady relative to the evolving solid temperature. Convective fluxes are evaluated using the first-order AUSM+up scheme \cite{liou2006sequel}, with face states taken from adjacent cells. Because no slope reconstruction is used, the Venkatakrishnan limiter does not affect these calculations. Viscous gradients are evaluated using a Green--Gauss procedure, and the viscous face flux is formed from averaged primitive states and gradients.

The discrete equations are relaxed using implicit backward Euler and local pseudo-time stepping. The Courant number starts at $0.05$ and is adapted within the range $0.02$--$0.4$. The linear systems are solved with BiCGSTAB and ILU preconditioning. During each coupling call, $T_w$ is held fixed and the flow solver advances for $N_f=500$ pseudo-time iterations. This is a fixed relaxation budget rather than a residual-based convergence criterion.

\begin{figure}[t]
  \centering
    \includegraphics[width=\linewidth]{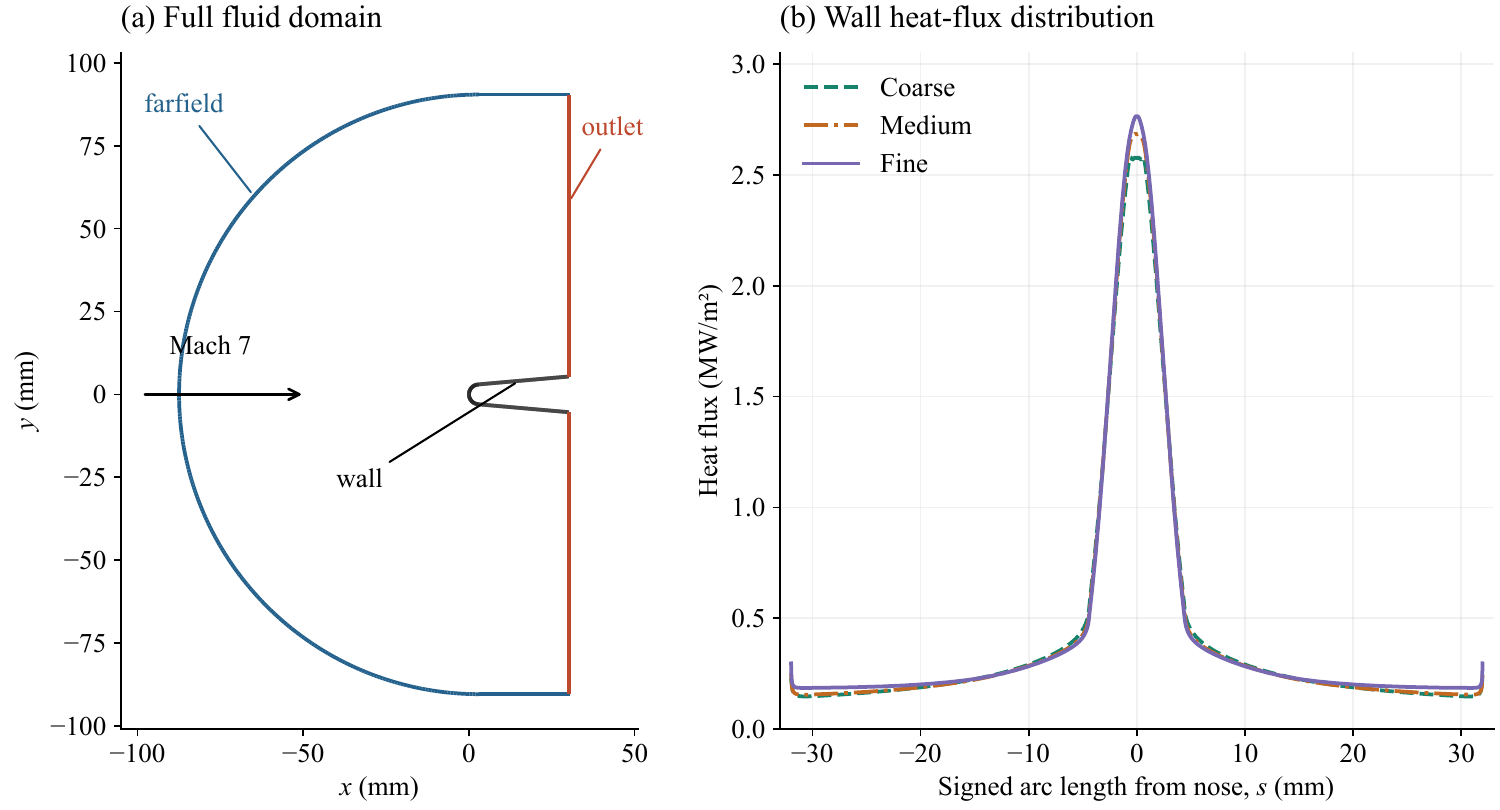}
    \caption{Fluid-domain and mesh assessment for the nominal leading-edge configuration: (a) computational boundaries and boundary markers; and (b) wall heat-flux distributions on the coarse, medium, and fine grids for the Mach~7 isothermal shock-generation case.}
    \label{Fig4a}
    \label{Fig4b}
\end{figure}

The fluid domain is discretized using an eight-block structured quadrilateral mesh, with polar clustering around the rounded leading edge of diameter $D=6\,\mathrm{mm}$. The medium grid used for production calculations contains $297\,287$ nodes and $295\,920$ cells, including $1\,097$ wall nodes. The first wall-normal spacing is $2\,\mu\mathrm{m}$ ($D/3000$), with a geometric growth factor of $1.01$ over the first twenty near-wall points. The far-field boundary surrounds the upstream nose and extends along the upper and lower outer boundaries to the downstream plane. Its upstream arc has a characteristic radius of approximately $15D$ ($90\,\mathrm{mm}$). The outlet is located at the downstream end of the modeled body. Fig.~\ref{Fig4a}(a) shows the domain and boundary markers for the nominal configuration.

Spatial sensitivity is assessed using the same isothermal shock-generation procedure on coarse, medium, and fine grids containing $73\,710$, $295\,920$, and $1\,185\,840$ cells, respectively. Their first wall-normal spacings are $4$, $2$, and $1\,\mu\mathrm{m}$. Fig.~\ref{Fig4b}(b) compares the resulting wall heat-flux profiles. At the minimum-$x$ wall node, the heat flux increases monotonically from $2.575$ to $2.683$ and $2.765\,\mathrm{MW\,m^{-2}}$ as the grid is refined. The coarse- and medium-grid values are $6.86\%$ and $2.97\%$ below the fine-grid value, respectively. The medium grid is therefore used as a compromise between computational cost and the observed difference in stagnation-region heating.

\subsection{Thermoelastic solver}
Geometric nonlinearity in the solid is represented using the Green--Lagrange strain tensor $\mathbf{E}$ and the second Piola--Kirchhoff stress tensor $\mathbf{S}$. The thermoelastic constitutive relation is written as
\begin{equation}
\mathbf{S} = \mathbf{C} : \mathbf{E}_e,
\qquad
\mathbf{E}_e = \mathbf{E} - \mathbf{E}_T,
\qquad
\mathbf{E} = \frac{1}{2} \left( \mathbf{F}^T \mathbf{F} - \mathbf{I} \right).
\end{equation}
Here, $:$ denotes double contraction, $\mathbf{F}$ is the deformation gradient, and $\mathbf{C}$ is the elasticity tensor. The solid is modeled under plane-strain conditions using four-node quadrilateral elements and an updated-Lagrangian formulation.

The corresponding Cauchy stress used in the current configuration is related to the second Piola--Kirchhoff stress through
\begin{equation}
\boldsymbol{\sigma}_s
=
\frac{1}{J}\mathbf{F}\mathbf{S}\mathbf{F}^{\mathsf T},
\qquad
J=\det\mathbf{F}.
\end{equation}
The elasticity tensor $\mathbf{C}$ is constructed from Young's modulus $E$ and Poisson's ratio $\nu$. These properties, together with the thermal expansion coefficient $\alpha$, thermal conductivity $k_s$, density, and specific heat, are held constant within each simulation. Temperature therefore affects the stress through the thermal-strain term, while geometric nonlinearity is retained in the deformation measure.

The isotropic thermal strain is represented by the following small-thermal-strain approximation:
 \begin{equation}
\mathbf{E}_T = \alpha (T - T_{\mathrm{ref}})\mathbf{I},
\end{equation}
Here, $\alpha$ is the coefficient of isotropic thermal expansion and $T_{\mathrm{ref}}$ is the stress-free reference temperature. The reference temperature is taken to be the initial freestream temperature. The predicted thermal and support stresses are therefore conditional on this reference state and the imposed structural restraint. No physical internal damping is specified.

The motion of the solid is governed by the dimensional balance of linear momentum in the current configuration,
\begin{equation}
  \rho_s \frac{D^2\mathbf{d}}{Dt^2}
  = \nabla_{\mathbf{x}}\!\cdot\boldsymbol{\sigma}_s
    + \rho_s\mathbf{b}_s,
  \qquad \mathbf{x}\in\Omega_s(t),
  \label{eq:solid-momentum}
\end{equation}
where
\begin{equation}
  \mathbf{x}=\boldsymbol{\chi}(\mathbf{X},t),
  \qquad
  \mathbf{d}(\mathbf{X},t)
  =\boldsymbol{\chi}(\mathbf{X},t)-\mathbf{X}.
\end{equation}
Here, $\mathbf{X}$ and $\mathbf{x}$ denote the reference and current positions, respectively; $\rho_s$ is the solid density in the current configuration; $\boldsymbol{\sigma}_s$ is the Cauchy stress tensor; and $\mathbf{b}_s$ is the body force per unit mass. The material derivative follows a solid material point, and $\nabla_{\mathbf{x}}$ denotes differentiation with respect to the current coordinates. Aerodynamic pressure enters through the surface-traction boundary condition, rather than the body-force term. All quantities are dimensional and expressed in SI units.

The transient thermal response of the leading-edge solid is described by
\begin{equation}
\rho_s c_s \frac{D T_s}{D t}
+ \nabla_{\mathbf{x}}\cdot\mathbf{q}_s
- Q = 0,
\end{equation}
where $c_s$ is the specific heat per unit mass, $\mathbf{q}_s$ is the conductive heat flux, and $Q$ is the volumetric heat-generation rate. The present calculations use $Q=0$. Thermoelastic work and mechanical dissipation are not considered in the thermal balance, so the temperature field is driven by conduction and the applied boundary heat loads.

The heat flux $\mathbf{q}_s$ is governed by Fourier’s law,
\begin{equation}
\mathbf{q}_s = -\boldsymbol{\kappa} \, (\nabla T_s),
\end{equation}
where $\boldsymbol{\kappa}$ is the thermal conductivity tensor. The thermal equation is discretized using linear finite elements and advanced in time with the trapezoidal scheme.

The equations of motion are discretized using the Galerkin finite-element method and advanced with the Hilber--Hughes--Taylor scheme \cite{hilber1977improved}. The parameters $\alpha_{\mathrm{HHT}}=0$, $\beta=1/4$, and $\gamma=1/2$ recover the second-order Newmark average-acceleration method. With this choice, the time integrator introduces no algorithmic damping, and no physical internal damping is specified.

\subsection{Interface transfer}
\label{sec:map}
\begin{figure}[!htbp]
    \centering
    \includegraphics[width=0.8\linewidth]{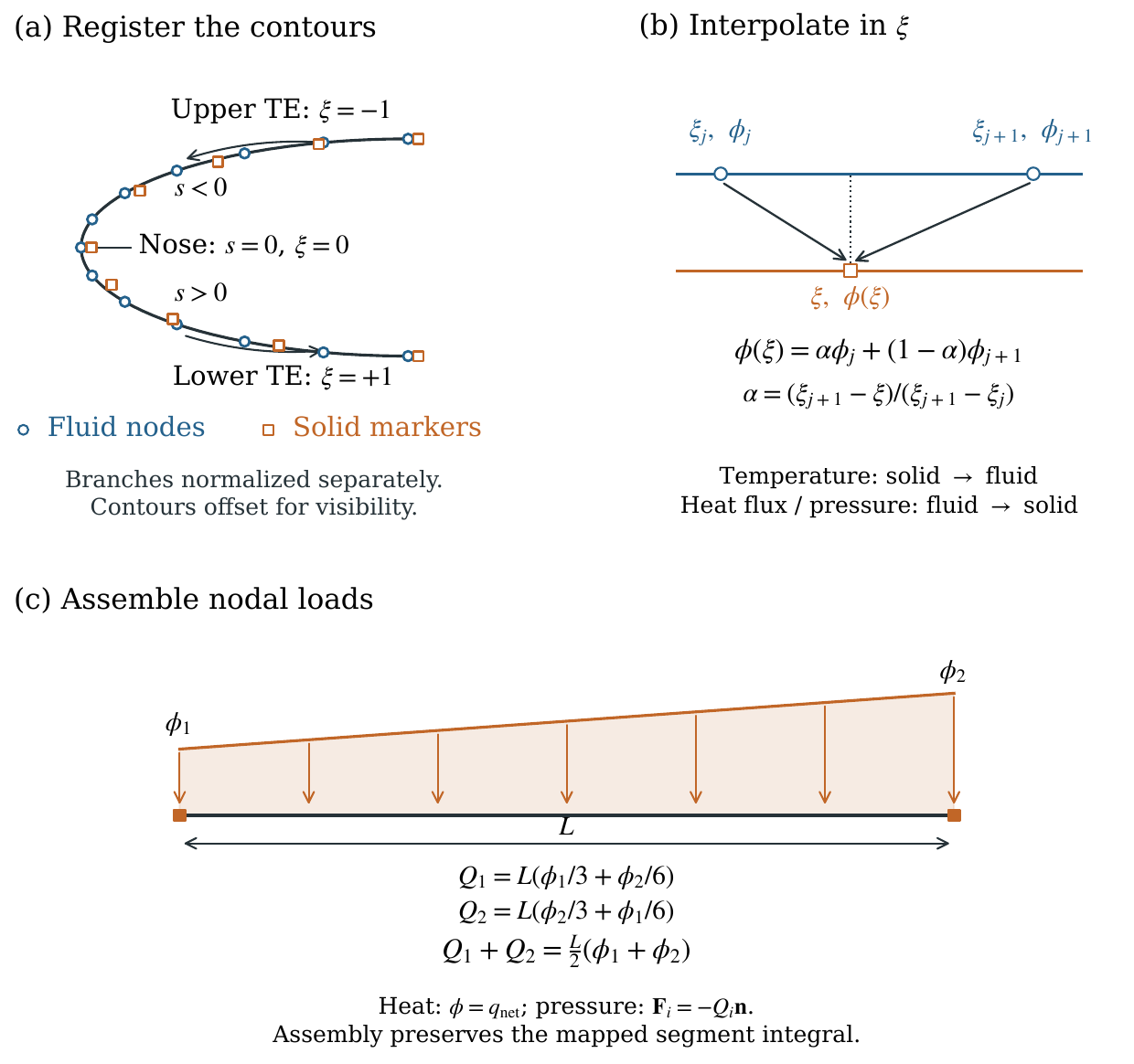}
    \caption{Transfer of wall temperature, aerodynamic heat flux, and pressure between the fluid and solid surface discretizations. Fields are interpolated using normalized contour position, and the resulting distributed loads are assembled consistently on the solid segments. The assembly preserves the integral of the destination interpolant.}
    \label{Fig5}
\end{figure}

In the current formulation, fluid wall nodes and solid surface markers can be at separate locations and do not coincide. Temperature, aerodynamic heat flux, and pressure are therefore transferred between the two discretizations using linear interpolation along a normalized leading-edge coordinate, as shown in Fig.~\ref{Fig5}.

Both surface polylines are ordered from the upper trailing edge, through the nose, to the lower trailing edge. Let $i_\mathrm{LE}$ denote the index of the minimum-$x$ node. The signed arc length measured from the nose is
\begin{equation}
  s_i
  = \sum_{k=1}^{i}\lVert\mathbf{x}_k-\mathbf{x}_{k-1}\rVert
  - \sum_{k=1}^{i_\mathrm{LE}}\lVert\mathbf{x}_k-\mathbf{x}_{k-1}\rVert,
\end{equation}
so $s<0$ on the upper surface and $s>0$ on the lower surface. The branches are normalized separately,
\begin{equation}
  \xi =
  \begin{cases}
    s/|s_{\mathrm{TE,u}}|, & s\le 0,\\
    s/|s_{\mathrm{TE,l}}|, & s>0,
  \end{cases}
\end{equation}
This normalization places the nose at $\xi=0$ and the upper and lower trailing edges at $\xi=-1$ and $\xi=1$, respectively. Corresponding values of $\xi$ are used to transfer fields between the fluid and solid surfaces. A destination location $\xi$ in the source interval $[\xi_j,\xi_{j+1}]$ receives
\begin{equation}
  \phi(\xi)
  = \alpha\,\phi_j + (1-\alpha)\,\phi_{j+1},
  \qquad
  \alpha
  = \mathrm{clip}\!\left(
      \frac{\xi_{j+1}-\xi}{\xi_{j+1}-\xi_j},\,0,\,1
    \right),
  \label{eq:interp}
\end{equation}
for $\phi\in\{T_w,q_\mathrm{aero},p_w\}$. Markers on the trailing-edge outlet strip that are not on the aerodynamic contour receive the value at the nearest source node. The interpolation does not generally preserve the integral of heat flux or pressure on the source mesh. The nodal assembly described below instead preserves the integral of the interpolated field on the destination segments.

On a surface segment of length $L$ with endpoint values $\phi_1$ and $\phi_2$, the consistent linear shape-function loads are
\begin{equation}
  Q_1 = L\left(\frac{\phi_1}{3}+\frac{\phi_2}{6}\right),
  \qquad
  Q_2 = L\left(\frac{\phi_2}{3}+\frac{\phi_1}{6}\right).
  \label{eq:peq}
\end{equation}

When $\phi=q_\mathrm{net}$, Eq.~\eqref{eq:peq} gives the consistent nodal heat loads on the flow-facing surface. When $\phi=p_w$, the same weights are multiplied by the inward segment normal and accumulated into the nodal force components $(F_x,F_y)$. For the polyline ordering used here, the outward unit normal is obtained by rotating the segment tangent clockwise:
\begin{equation}
\mathbf{n}
=
\frac{1}{L}
\left(y_2-y_1,\;x_1-x_2\right).
\end{equation}

\section{Heat-Pipe Design Workflow and Reduced-Order Coupling with FTSI}
\label{sec:heatpipe}
The heat pipe contains multiple coupled length scales, ranging from the liquid-vapor interface at the wick pore to the full wedge length of the leading edge. Direct resolution of all of these scales inside a fully coupled FTSI calculation would be prohibitively expensive. The present study, therefore, adopts a quasi-steady one-dimensional wedge model for the internal heat pipe and evaluates it as a reduced internal closure at each coupled time level. This approximation retains the dominant wall, wick, interface, and vapor-core transport mechanisms while remaining inexpensive enough to embed in the larger thermo-structural calculation. The overall assessment is split into two levels: a fast standalone analytical design map is used first to narrow the geometry and material search space, and a temperature-driven reduced-order model is then embedded in the coupled FTSI solver to interrogate selected cases in higher fidelity.

\begin{figure}[!htbp]
    \centering
    \includegraphics[width=0.9\linewidth]{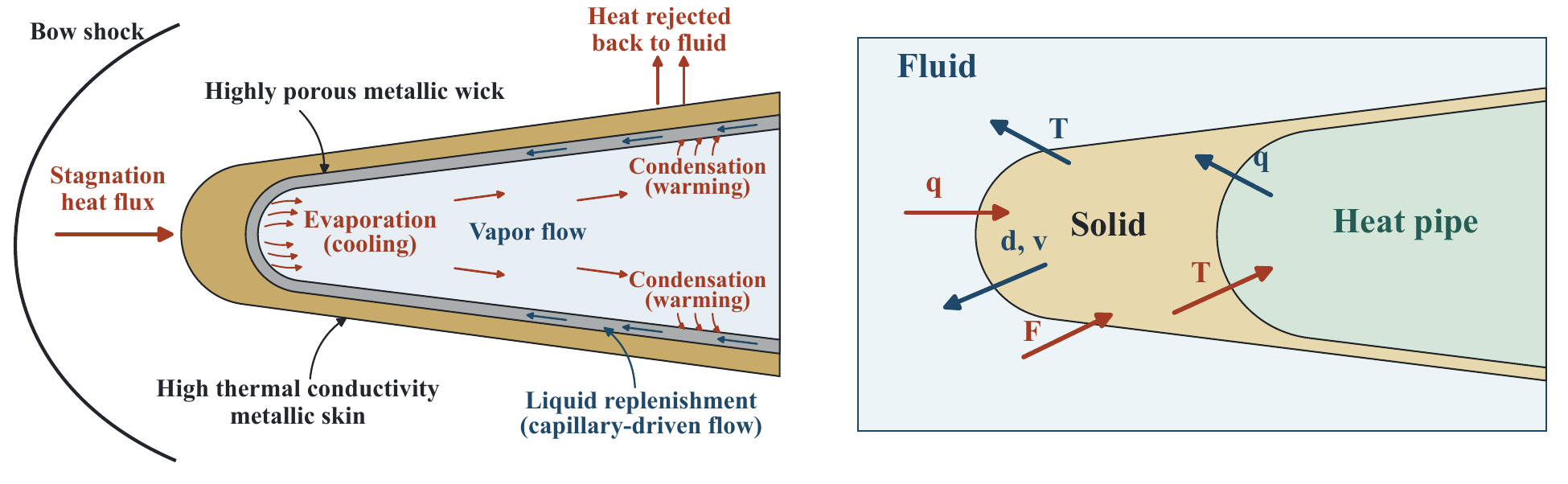}
    \caption{Coupling between the external flow, thermoelastic solid, and reduced-order heat-pipe model. The solid supplies the internal wall-temperature distribution to the heat-pipe model, which returns a redistributed heat flux. The external flow exchanges wall temperature and aerodynamic loading with the solid.}
    \label{Fig6}
\end{figure}

In the coupled formulation, the heat pipe is coupled only to the thermo-structural domain and there is no direct interface between the heat pipe model and the external flow solver. The thermoelastic solver provides the wall-temperature distribution along the embedded heat pipe boundary, and the heat pipe model returns the redistributed heat flux, which is used as an internal thermal boundary condition. This exchange is shown schematically in Fig.~\ref{Fig6}. The ROM input is the finite-element temperature on the internal solid boundary, assigned the wall--wick interface temperature $T_{WL}$. The finite-element model resolves conduction through the solid wall. The temperature-driven heat-pipe closure retains the wick resistance $b_{\mathrm{wick}}/k_{\mathrm{wick}}$ per unit area.

\FloatBarrier

\subsection{Steady wedge heat pipe model}
The steady one-dimensional model follows the wedge heat-pipe formulation of \citeauthor{kasen2013thermal}~\cite{kasen2013thermal}. The model combines capillary pressure balance, liquid return, conduction through the wall and wick, interfacial phase change, and vapor transport to determine the thermal and pressure fields along the pipe. The governing relations and the assumptions used in the present implementation are summarized below.
\begin{itemize}
\item \textbf{Capillary Pressure Balance (Laplace Equation):}
\begin{equation}
P_C(x) = P_{LV-EQ}(x) - P_{LV-EQ}(x=0) + \frac{2\sigma_{LV}}{R_P} - \Delta P_L|_0^x - \Delta P_G
\end{equation}
Here, $P_C(x)$ is the local capillary-pressure quantity, $P_{LV-EQ}$ is the local equilibrium vapor pressure, $\sigma_{LV}$ is the liquid--vapor surface tension, $R_P$ is the effective capillary radius, and $\Delta P_L$ is the liquid pressure drop. The term $\Delta P_G$ represents the gravitational pressure contribution used in the present model.

\item \textbf{Liquid Pressure Drop:}
 \begin{equation}
\Delta P_L |_{0}^{x} = \frac{\mu_L}{\rho_L \lambda A_W K} \int_0^x Q(\zeta)\,d\zeta
\end{equation}
Here, $\mu_L$ and $\rho_L$ are the liquid viscosity and density, $\lambda$ is the latent heat of vaporization, $A_W$ is the wick flow area, and $K$ is the wick permeability. The quantity $Q(x)$ denotes the axial heat transport rate associated with the vapor/liquid mass flow. Under the model assumptions, $Q/\lambda$ is the corresponding mass-flow rate and $dQ/dx$ is the heat transferred per unit axial length.

\item \textbf{Kelvin (Thermodynamic Equilibrium) Equation:}
\begin{equation}
P_{LV-EQ} = P_{V,REF} \times \exp\left[ \frac{M(\lambda \rho_L (T_{LV} - T_{V,REF}) - P_C T_{V,REF})}{\rho_L R T_{LV} T_{V,REF}} \right]
\end{equation}
This relation gives the equilibrium vapor pressure at the liquid--vapor interface in terms of the interface temperature $T_{LV}$ and capillary-pressure quantity $P_C$. Here, $M$ is the working-fluid molar mass, $R$ is the universal gas constant, and $P_{V,\mathrm{REF}}$ and $T_{V,\mathrm{REF}}$ are the reference vapor pressure and temperature.

\item \textbf{Wall/Wick and Wick/Vapor Heat Balances:}

\begin{equation}
T_{LV} = (T_{WL} - T_W) \frac{k_\text{wall} b_\text{wick}}{k_\text{wick} b_\text{wall}} + T_{WL}
\end{equation}

\begin{equation}
T_{WL} = \frac{b_\text{wick}}{2Wk_\text{wick}} \frac{dQ}{dx} + T_{LV}
\end{equation}
Here, $T_W$ is the outer wall temperature, $T_{WL}$ is the wall--wick interface temperature, and $T_{LV}$ is the liquid--vapor interface temperature. The quantities $k_{\mathrm{wall}}$ and $k_{\mathrm{wick}}$ are the wall and wick thermal conductivities, while $b_{\mathrm{wall}}$ and $b_{\mathrm{wick}}$ are their thicknesses. The width of one wedge face is $W$, and $dQ/dx$ is the heat-transfer rate per unit axial length. The factor $2W$ represents the two interfacial faces in the symmetric wedge model.

The standalone screening calculation uses the symmetric two-face wedge geometry. Under that symmetry assumption,
\[
q''=\frac{1}{2W}\frac{dQ}{dx}
\]
is the heat flux per unit area on either face. In the coupled calculation, the ROM is evaluated separately for the upper and lower internal boundaries, allowing their wall-temperature profiles to differ. The returned flux density is applied once to each corresponding boundary.

With $q''$ defined as positive from the solid into the heat pipe, the solid nodal thermal load is
\begin{equation}
f_i=-\int_{\Gamma}N_i q''\,\mathrm ds
\end{equation}
in the two-dimensional, per-unit-depth formulation. The separate ROM evaluations do not enforce a common vapor state or heat exchange between the upper and lower faces.

\item \textbf{Phase Change (Schrage Equation):}

 \begin{equation}
\frac{dQ}{dx} = \lambda\frac{4c}{2-c}\left(\frac{M}{2\pi R}\right)^{1/2}\left(\frac{P_{LV-EQ}}{T_{LV}^{1/2}} - \frac{P_V}{T_V^{1/2}}\right)WF
\end{equation}
Here, $c$ is the accommodation coefficient, $M$ is the working-fluid molar mass, $R$ is the universal gas constant, and $F$ is the active interfacial fraction used in the implementation. The pressure--temperature terms represent the difference between evaporation and condensation at the liquid--vapor interface.

\item \textbf{Vapor Momentum Conservation:}

\begin{equation}
dP_V = -\frac{\beta}{\rho_V A_V^2 \lambda^2} \left(2QdQ - \frac{Q^2}{\rho_V} d\rho_V - \frac{Q^2}{A_V} dA_V\right) - \frac{2\mu_V f_{ReV}(W+2H_V)^2 \cos\varphi}{\lambda \rho_V A_V^3} Q dx
\end{equation}
In this expression, $\rho_V$ and $\mu_V$ are the vapor density and viscosity, $A_V$ is the vapor-channel cross-sectional area, $\beta$ is the momentum correction factor, and $\varphi$ is the wedge half-angle. The quantity $f_{\mathrm{Re},V}$ is the friction-factor--Reynolds-number product used to represent viscous pressure loss.

The calculations use an accommodation coefficient $c=1$, an active interfacial fraction $F=0.05$, and a momentum correction factor $\beta=4/3$. Vapor-wall friction is represented by the constant laminar friction--Reynolds product $f_{\mathrm{Re},V}=54$; no transition to a turbulent vapor-friction model is included. The vapor sound speed is $a_V=\sqrt{\gamma_VRT_V/M}$ and $M_V=u_V/a_V$. For lithium, $\gamma_V=5/3$ and $M=0.00694\,\mathrm{kg\,mol^{-1}}$; the sodium dataset uses $1.6$ and $0.023\,\mathrm{kg\,mol^{-1}}$, respectively. The channel geometry is:
\begin{equation}
\begin{aligned}
H_V(x)&=r_\mathrm{LE}\bigl[\cos\phi-(\pi/2-\phi)\sin\phi\bigr]\\
&\quad-(b_\mathrm{wall}+b_\mathrm{wick})\sec\phi+x\tan\phi,\\
A_V(x)&=2WH_V(x),\qquad A_W=2Wb_\mathrm{wick}.
\end{aligned}
\end{equation}

\item \textbf{Vapor Thermodynamics:}

\begin{equation}
P_V = \frac{\rho_V R T_V}{M}
\end{equation}

This is the ideal gas law, which relates vapor pressure, density, and temperature.

\item \textbf{Clausius-Clapeyron Relation:}

\begin{equation}
P_V = P_{V,REF} \times \exp \left[ \frac{M\lambda}{R} \left( \frac{1}{T_{V,REF}} - \frac{1}{T_V} \right) \right]
\end{equation}
This relation provides the saturation pressure associated with the vapor temperature under the model assumptions, with $\lambda$ treated as specified in the working-fluid property model.

The pipe is closed at both ends, giving $Q(0)=Q(L_t)=0$. For the standalone screening calculation, the operating temperature is obtained from an integrated heat balance. The axial march begins with $T_V(0)=T_{V,0}$ and $P_V(0)=p_{\mathrm{sat}}(T_{V,0})$; no independent vapor or liquid pressure is prescribed at the downstream end.

The capillary relation includes the gravitational contribution $\Delta P_G=2\rho_L g H_V(L_e)\sin\phi$, with $g=9.80665\,\mathrm{m\,s^{-2}}$. No distributed axial gravity or prescribed vehicle-acceleration term is included. Non-condensable gas, entrainment, and wick boiling are also omitted.
\end{itemize}

\FloatBarrier
\subsection{Standalone Analytical Heat Pipe Design Analysis}
The standalone steady heat-pipe model is used as the first stage of the design workflow for leading-edge hypersonic thermal management.  It screens flight conditions, geometries, and material combinations against the prescribed thermal and internal operating criteria. The model combines an estimate of external heating with radiation, axial heat transport, capillary liquid return, and vapor-flow constraints. The resulting maps identify candidates for further assessment with the coupled FTSI framework.

For each flight condition \((M_\infty,h)\), freestream properties are obtained from a standard atmosphere relation~\cite{atmosphere1976us},
\begin{equation}
\rho_\infty=\rho_\infty(h),\qquad
T_\infty=T_\infty(h),\qquad
a_\infty=a_\infty(h),\qquad
U_\infty=M_\infty a_\infty.
\end{equation}
Here, $h$ denotes the flight altitude, and the atmospheric properties are evaluated in SI units using the standard atmosphere relation~\cite{atmosphere1976us}. The external thermal load is represented as a net flux,
\begin{equation}
q_{\mathrm{net}}(x)=q_{\mathrm{aero}}(x)-q_{\mathrm{rad}},
\end{equation}
with radiative cooling
\begin{equation}
q_{\mathrm{rad}}=\epsilon\,\sigma_{\mathrm{SB}}\left(T_w^4-T_{\mathrm{env}}^4\right)
\end{equation}
The screening calculations use an emissivity $\varepsilon=0.8$, an effective view factor of unity, and $T_{\mathrm{env}}=T_\infty(h)$. A Fay-Riddell-type stagnation estimate defines the aerodynamic heating scale~\cite{anderson1989hypersonic},
\begin{equation}
q_{\mathrm{stag}}
=0.57\,Pr_e^{-0.6}\,(\rho_e\mu_e)^{0.5}\,(h_{aw,e}-h_w)
\left(\frac{du_e}{ds}\right)^{0.5}
\end{equation}

Here, the subscript $e$ denotes the boundary-layer edge, $h_{aw,e}$ is the assumed recovery or adiabatic-wall enthalpy, $h_w$ is the wall enthalpy, and $(du_e/ds)$ is the edge-velocity gradient evaluated at the stagnation region. The coefficient $0.57$ is used for the two-dimensional laminar stagnation-heating estimate \cite{anderson1989hypersonic}.

An assumed distribution is used to extend this stagnation heating scale along the screened leading-edge surface \((0\le x\le L_{e,\mathrm{LE}})\),
\begin{equation}
q_{\mathrm{aero}}(x)=q_{\mathrm{stag}}[\cos\theta(x)]^m,\qquad
\theta(x)=\frac{x}{R_{\mathrm{LE}}},
\end{equation}
and over the downstream flat segment \((x>L_{e,\mathrm{LE}})\),
\begin{equation}
q_{\mathrm{aero}}(x)=q_{\mathrm{sh}}
\exp\!\left[-\frac{x-L_{e,\mathrm{LE}}}{L_d}\right],\qquad
q_{\mathrm{sh}}=q_{\mathrm{stag}}[\cos\theta_{\mathrm{sh}}]^m,\quad
\theta_{\mathrm{sh}}=\frac{L_{e,\mathrm{LE}}}{R_{\mathrm{LE}}}
\end{equation}

In these piecewise heating relations, $x$ is a distance along the screened surface path, as required by $\theta=x/R_{\mathrm{LE}}$; it should be distinguished from the Cartesian axial coordinate used in the coupled-field plots. The exponent used is $m=0.5$. With nose radius $r_\mathrm{LE}=3\,\mathrm{mm}$ and wedge half-angle $\phi=5^\circ$, the circular path length is $L_{e,\mathrm{LE}}=r_\mathrm{LE}(\pi/2-\phi)\cos\phi$. The exponential decay length is $L_d=0.35\,L_{e,\mathrm{LE}}$, and the total path is $L_t=L_{e,\mathrm{LE}}+L_f\cos\phi$. Here $L_f$ is the axial length of the flat face.

For each candidate design, a reference vapor temperature $T_{V0}$ is determined by seeking a balance between the integrated aerodynamic heat input and radiative heat rejection:
\begin{equation}
R_Q(T_{V0})
=
\int_0^{L_t}q_{\mathrm{net}}(x;T_{V0})\,\mathrm dx
\approx 0.
\end{equation}
During this root calculation, the wall enthalpy used in $q_{\mathrm{stag}}$ and the wall temperature used in the radiation relation are evaluated at $T_{V0}$. Thus, the external heat balance uses a single reference temperature for each candidate. Once the root is accepted, the one-dimensional pipe march provides the nonuniform wall, wick, interface, and vapor profiles.

The resulting \(q_{\mathrm{net}}(x)\) is passed to the one-dimensional heat pipe core solver, which returns coupled wall, wick, liquid-vapor interface, and vapor-flow fields. The station equations are solved with a Levenberg--Marquardt \texttt{fsolve} procedure using function and step tolerances of $10^{-8}$, a maximum of $120$ iterations, and at most $600$ function evaluations. The global heat-balance acceptance criterion is $|R_Q|\le 10^{-3}q_\mathrm{peak}\,L_t$. If the bracket is not found, the smallest residual is accepted when $|R_Q|\le 5\times 10^{-3}q_\mathrm{peak}\,L_t$. During the axial march, a station is rejected if $P_C<-10\,\mathrm{kPa}$ or $M_V>1.2$. Accepted solutions are subsequently evaluated using the screening quantities $P_{C,\min}$, $M_{V,\max}$, and $T_{W,\max}$. In addition, auxiliary profiles \(P_V(x)\), \(P_{LV}(x)\), \(T_{LV}(x)\), \(T_{WL}(x)\), and \(T_V(x)\) are retained for detailed diagnostics and axial-profile plots.

An approximate thermal-stress criterion is included in the screening stage using the wall temperature difference at the leading edge,
\begin{equation}
\Delta T_0=T_W(0)-T_{WL}(0).
\end{equation}
The corresponding first-order stress estimate is
\begin{equation}
\sigma_{\mathrm{th},0}
=
\pm\frac{\alpha E\Delta T_0}{2(1-\nu)},
\end{equation}
where $\alpha$, $E$, and $\nu$ are the thermal expansion coefficient, Young's modulus, and Poisson's ratio of the wall material. The design satisfies this screening criterion when
\begin{equation}
|\sigma_{\mathrm{th},0}|\leq\sigma_y.
\end{equation}
This estimate is used for rapid screening and in addition to the spatial stress calculation in the coupled thermoelastic model.

A design is classified as feasible only if all required conditions are met simultaneously: nonlinear solver convergence, acceptable global heat-balance residual, non-negative minimum capillary pressure,  prescribed subsonic screening threshold \((M_{V,\max}\le 0.9)\), wall temperature below the material thermal limit \((T_{W,\max}\le T_{\mathrm{melt}})\), and thermal stress below the material's yield stress. In this way, the standalone analytical stage provides a rapid, physics-based map of design margins and a structured down-selection of candidates for subsequent high-fidelity analysis.

Although this screening study is not yet two-way coupled to the CFD/FEM solver, it is useful for identifying the regions of Mach-altitude space in which the present concept is worth examining with the higher-fidelity coupled framework.
\FloatBarrier
\subsection{Reduced-Order Model for Coupled FTSI}
The one-dimensional heat-pipe model is efficient for standalone screening, but its nonlinear equations would need to be solved repeatedly during the coupled calculation. A reduced-order model (ROM) is therefore constructed offline from one-dimensional model solutions and used to evaluate the heat-pipe response during the solid substeps. The ROM maps the internal wall-temperature distribution to the redistributed heat flux and selected operating indicators.

The temperature supplied to the ROM is the wall--wick interface temperature $T_{WL}$. For each modeled pipe surface, this temperature is represented using a Legendre expansion,
\begin{equation}
T_{WL}(\xi)=\sum_{k=0}^{K}b_kP_k(\xi),
\qquad \xi\in[-1,1],
\end{equation}
where $P_k$ is the $k$th Legendre polynomial and $b_k$ is its coefficient. In the present implementation, \(K=6\), so the ROM input is the seven-dimensional coefficient vector
\begin{equation}
\mathbf{b}=[b_0,b_1,\ldots,b_6]^T.
\end{equation}
The coefficients are obtained from an unweighted discrete least-squares fit to $P_0,\ldots,P_6$. During training, $\xi$ is obtained by mapping the heat-pipe arc-length coordinate to $[-1,1]$. During the coupled calculation, the fit instead uses a node-index coordinate defined over the unique streamwise stations of each wall.

For the Mach~7 example discussed below, the degree-six fit has a root-mean-square error of $1.9\,\mathrm{K}$ at the wall nodes. The Legendre expansion provides a compact representation of the imposed temperature profile; its accuracy depends on both the polynomial order and the coordinate used in the fit.

Training profiles are generated offline by Latin-hypercube sampling (LHS) of the coefficient vector $\mathbf{b}$ within the prescribed bounds. For each sampled profile, the one-dimensional heat-pipe equations are solved to obtain the redistributed wall heat flux and the associated operating quantities. These solutions form the reference dataset for construction of the ROM. Let the assembled heat-flux snapshot matrix be
\begin{equation}
\mathbf{Q}=[\mathbf{q}_1-\bar{\mathbf{q}}\ \mathbf{q}_2-\bar{\mathbf{q}}\ \cdots\ \mathbf{q}_{N_\textrm{snap}}-\bar{\mathbf{q}}]\in\mathbb{R}^{N_x\times N_\textrm{snap}},
\end{equation}
where \(N_x\) is the number of axial grid points and \(N_\textrm{snap}\) is the number of snapshots. A thin singular value decomposition,
\begin{equation}
\mathbf{Q}=\mathbf{U}\boldsymbol{\Sigma}\mathbf{V}^T,
\end{equation}
is used to obtain POD modes. The number of retained POD modes, $r$, is selected using the fraction of the centered snapshot variance represented by the retained singular values:
 \begin{equation}
\frac{\sum_{i=1}^{r}\sigma_i^2}{\sum_{i=1}^{\min(N_x,N_\textrm{snap})}\sigma_i^2}\ge \eta.
\end{equation}
The present model uses $\eta=0.9999$, corresponding to $99.99\%$ of the squared singular values of the centered training snapshot matrix.

Each heat-flux snapshot is then approximated in reduced coordinates:
\begin{equation}
\mathbf{q}\approx \bar{\mathbf{q}}+\mathbf{U}_r\mathbf{a},
\end{equation}
where \(\bar{\mathbf{q}}\) is the mean flux, \(\mathbf{U}_r\) contains retained POD modes, and \(\mathbf{a}\in\mathbb{R}^r\) is the modal-amplitude vector. Polynomial regression is used to map the normalized Legendre coefficients $\tilde{\mathbf{b}}$ to the POD amplitudes and selected scalar outputs:
\begin{equation}
\tilde{\mathbf{b}}\mapsto
\left\{\mathbf{a},\ T_{V0},\ p_{c,\min},\ M_{V,\max}\right\}.
\end{equation}
During the coupled calculation, the wall-temperature coefficients are normalized, the polynomial maps are evaluated, and the heat-flux distribution is reconstructed from the retained POD modes. The vapor-temperature, capillary-pressure, and vapor-Mach outputs are evaluated as separate surrogate predictions.

\begin{figure}[t]
  \centering
  \includegraphics[width=0.9\textwidth]{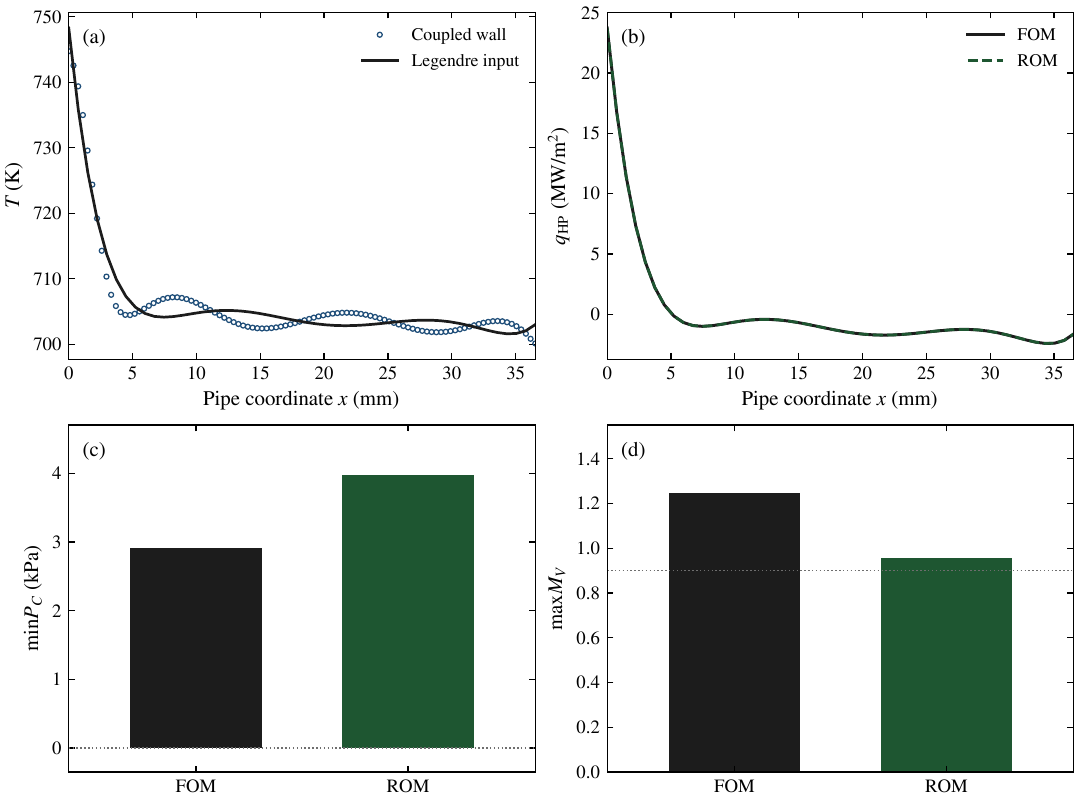}
    \caption{Comparison of the one-dimensional heat-pipe model and the reduced-order model for an upper-wall temperature profile from the Mach~7 coupled calculation. The mean Legendre coefficient lies below the lower bound of the ROM training set, so this example includes extrapolation.}
    \label{Fig7}
\end{figure}

Fig.~\ref{Fig7} compares the two models at a temperature taken from the coupled calculation while the nose is still hotter than the downstream wall. The sample is the upper heat-pipe wall of the Mach~$7$ case. The nodal temperature falls from $745\,\mathrm{K}$ at the nose to about $702\,\mathrm{K}$ downstream. The degree-6 projection follows that drop: on the wall nodes its root-mean-square error is $1.9\,\mathrm{K}$ and its largest pointwise error is $4.2\,\mathrm{K}$. The same coefficients are the input of both the steady model and the reduced-order map. The mean coefficient is $706\,\mathrm{K}$, below the $750\,\mathrm{K}$ floor of the training box; this comparison therefore includes extrapolation, and the higher coefficients lie inside their bounds. On the fifty-point heat pipe grid, the heat-flux profiles agree to a relative discrete $L^2$ norm of $8.8\times 10^{-15}$. The scalar limits are $\min P_C=2.91\,\mathrm{kPa}$ and $\max M_V=1.25$ for the steady model, and $3.98\,\mathrm{kPa}$ and $0.96$ for the reduced-order model. Both stay positive in capillary pressure, and both exceed the adopted screening threshold of $0.9$. The steady-model value also exceeds unity, whereas the ROM value does not.

The trapezoidal integral of the plotted heat flux is zero, consistent with the closed-pipe balance. The first $5.2\,\mathrm{mm}$ transfers approximately $4.07\times10^4\,\mathrm{W/m}$ into the pipe, which is returned to the solid over the remaining $31.3\,\mathrm{mm}$. The large evaporator peak dominates the linear-scale plot.

A separate training dataset and POD basis are constructed for each heat-pipe geometry used in the coupled simulations. The seven Legendre coefficients describe the temperature profile for that geometry; wick permeability, pore radius, wall thickness, and vapor-channel geometry are fixed during training and are not independent inputs to the surrogate. The setup causes the ROM to accelerate repeated heat-pipe evaluations within the FTSI calculation for the geometries for which it has been trained. The solid supplies the internal wall temperature, and the ROM returns the redistributed heat flux and predicted operating indicators.

\section{Results and Discussion}
\label{sec:results}
The results follow the multi-fidelity workflow introduced above. We first use the analytical model to identify operating regions in Mach--altitude space and examine how heat-pipe geometry and material properties affect the screening limits. We then consider representative coupled simulations at an altitude of $30\,\mathrm{km}$, comparing matched configurations with and without heat-pipe transport. The coupled results are used to examine temperature redistribution, von Mises stress, and deformation as the Mach number, tip standoff, heat-pipe length, and angle of attack are varied. Finally, we consider the predicted heat-pipe operating indicators and the aerodynamic response to the redistributed wall-temperature profiles.
\FloatBarrier
\subsection{Analytical Design Map}
\label{sec:analytical_design_map}
The analytical model is first used to screen the effects of heat-pipe flat length, wall thickness, and selected wall--wick--working-fluid combinations over the prescribed flight conditions. The resulting maps identify where the candidate configurations satisfy the thermal and internal operating criteria introduced in Sec.~\ref{sec:heatpipe}. They also provide a basis for selecting representative cases for the more detailed coupled calculations.

Four wall--working-fluid combinations are considered: IN718/sodium, IN718/lithium, TZM/lithium, and C-103/lithium. Each combination is assessed against the property-range, wall-temperature, capillary, vapor-flow, and stress criteria described in Sec.~\ref{sec:heatpipe}. The sodium cases occupy the lower-Mach part of the sampled domain, while lithium extends the calculated operating region to higher temperatures and Mach numbers. The lithium results also show how the wall material changes the temperature-based boundary.

All four combinations use a nose radius of $3~\mathrm{mm}$, a wedge half-angle of $5^\circ$, a width of $21.2~\mathrm{mm}$, and a wick thickness of $0.71~\mathrm{mm}$. The prescribed wick permeability, porosity, and pore radius are $7.74\times10^{-9}~\mathrm{m^2}$, $0.97$, and $10~\mu\mathrm{m}$, respectively.

IN718/sodium is evaluated from Mach $3$ to $9$, IN718/lithium from Mach $6$ to $14$, and TZM/lithium and C-103/lithium from Mach $6$ to $20$. The calculations use a Mach-number increment of $0.1$ and an altitude increment of $1~\mathrm{km}$ from sea level to $50~\mathrm{km}$. Wall thicknesses of $0.10$ and $1.00~\mathrm{mm}$ and flat lengths of $10$, $30$, $60$, $90$, and $140~\mathrm{mm}$ are considered.

\FloatBarrier
\subsubsection{Feasible region in the flight envelope}
\label{sec:design-map-region}
\begin{figure}[!htbp]
  \centering
  \includegraphics[width=0.9\linewidth]{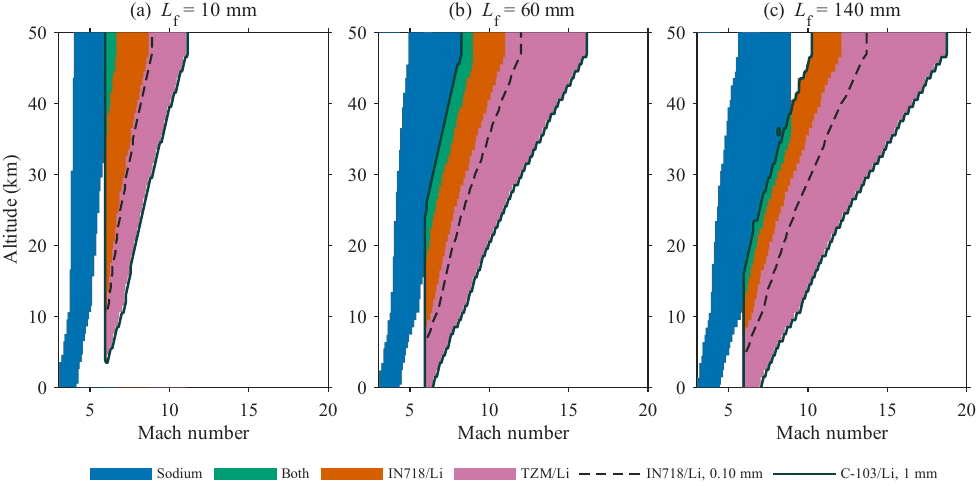}
    \caption{Analytical Mach--altitude operating regions for flat lengths of (a) $10$, (b) $60$, and (c) $140~\mathrm{mm}$, using a $10~\mu\mathrm{m}$ pore radius. The filled regions and solid C-103/lithium contour correspond to a $1.00~\mathrm{mm}$ wall. The dashed line shows the upper boundary for IN718/lithium with a $0.10~\mathrm{mm}$ wall.}
      \label{Fig8}
\end{figure}

Fig.~\ref{Fig8} compares the accepted Mach--altitude regions for a $1.00~\mathrm{mm}$ wall at three flat lengths. The filled regions identify the IN718/sodium and IN718/lithium solutions, their overlap, and the additional region accepted for TZM/lithium. The solid contour marks the C-103/lithium region, including portions that overlap the filled regions.

The dashed line shows the upper boundary for an IN718/lithium wall of thickness $0.10~\mathrm{mm}$. A separate sodium boundary is not shown because the two sampled wall thicknesses give the same sodium classifications at the resolution of the sweep.

The IN718/sodium region is bounded primarily by the prescribed vapor-property interval, $800\leq T_V\leq1250~\mathrm{K}$, rather than by the calculated capillary-pressure or vapor-Mach criteria. Within the accepted region, the maximum outer-wall temperature remains below $1413~\mathrm{K}$, the minimum capillary-pressure indicator exceeds $7.3~\mathrm{kPa}$, and the maximum vapor Mach number is below $0.08$.

Increasing the flat length shifts both ends of the calculated Mach-number interval upward. The additional radiating area can accommodate a larger heat input before the upper temperature bound is reached, but more heating is also needed to raise the vapor temperature above the lower bound. At sea level, the sampled interval begins near Mach~$3.1$ and extends to approximately Mach $4.2$--$4.5$. The intervals at $30$ and $50~\mathrm{km}$ are summarized in Table~\ref{tab:sodium-window}. At $50~\mathrm{km}$, the $60$, $90$, and $140~\mathrm{mm}$ configurations still satisfy the screening criteria at the upper sampled value of Mach~$9$. Their corresponding vapor temperatures are $1227$, $1157$, and $1087~\mathrm{K}$.

\begin{table}[t]
  \caption{Lowest and highest accepted Mach numbers for IN718/sodium at $30$ and $50~\mathrm{km}$ for a $1.00~\mathrm{mm}$ wall and a $10~\mu\mathrm{m}$ pore. Entries at Mach~$9.0$ reach the upper limit of the sampled range.}
\label{tab:sodium-window}
  \centering
  \begin{tabular}{lcccc}
    \toprule
    & \multicolumn{2}{c}{$30~\mathrm{km}$} & \multicolumn{2}{c}{$50~\mathrm{km}$} \\
    \cmidrule(lr){2-3}\cmidrule(lr){4-5}
    $L_f$ (mm) & lowest & highest & lowest & highest \\
    \midrule
    10  & 3.9 & 5.8 & 4.1 & 6.7 \\
    30  & 4.2 & 6.5 & 4.6 & 8.0 \\
    60  & 4.3 & 7.1 & 5.0 & 9.0 \\
    90  & 4.5 & 7.6 & 5.3 & 9.0 \\
    140 & 4.6 & 8.1 & 5.7 & 9.0 \\
    \bottomrule
  \end{tabular}
\end{table}

For IN718/lithium, the upper Mach-number boundary is controlled by the prescribed outer-wall temperature cutoff of $1609~\mathrm{K}$. The accepted cases have minimum capillary-pressure indicators above $36~\mathrm{kPa}$. At the low-temperature, high-altitude edge of the sampled domain, $34$ solutions are excluded because $M_{V,\max}>0.9$. The overlap with IN718/sodium in Fig.~\ref{Fig8} identifies flight conditions at which both combinations satisfy their respective screening criteria.

Reducing the wall thickness lowers the temperature drop across the wall and moves the temperature-controlled boundary to higher Mach numbers. At $30~\mathrm{km}$, the $1.00~\mathrm{mm}$ wall reaches upper Mach numbers of $7.2$, $8.0$, $8.5$, $8.8$, and $9.1$ as the flat length increases from $10$ to $140~\mathrm{mm}$ (Table~\ref{tab:mach-envelope}). For the $0.10~\mathrm{mm}$ wall at $50~\mathrm{km}$, the corresponding values are $8.9$, $10.6$, $12.0$, $12.8$, and $13.7$.

\begin{table}[t]
  \caption{Highest feasible Mach number for IN718/lithium at a $10~\mu\mathrm{m}$ pore. The boundary is the last feasible point on a Mach grid of spacing $0.1$.}
  \label{tab:mach-envelope}
  \centering
  \begin{tabular}{lcccc}
    \toprule
    & \multicolumn{2}{c}{$30~\mathrm{km}$} & \multicolumn{2}{c}{$50~\mathrm{km}$} \\
    \cmidrule(lr){2-3}\cmidrule(lr){4-5}
    $L_f$ (mm) & $0.10~\mathrm{mm}$ & $1.00~\mathrm{mm}$ & $0.10~\mathrm{mm}$ & $1.00~\mathrm{mm}$ \\
    \midrule
    10  & 7.3 & 7.2 &  8.9 &  8.7 \\
    30  & 8.3 & 8.0 & 10.6 & 10.1 \\
    60  & 9.1 & 8.5 & 12.0 & 11.0 \\
    90  & 9.6 & 8.8 & 12.8 & 11.6 \\
    140 & 10.2 & 9.1 & 13.7 & 12.1 \\
    \bottomrule
  \end{tabular}
\end{table}
Replacing IN718 with C-103 or TZM extends the calculated lithium operating region because of the prescribed wall conductivities and temperature limits. The C-103 model uses a conductivity of $41.9~\mathrm{W\,m^{-1}\,K^{-1}}$ and a temperature cutoff of $2623~\mathrm{K}$. Its highest accepted wall temperature is $2491~\mathrm{K}$. For TZM, the highest accepted wall temperature is $2268~\mathrm{K}$, below the prescribed cutoff of $2896~\mathrm{K}$.

The C-103/lithium and TZM/lithium classifications coincide at the sampled points, although their predicted wall temperatures differ. For flat lengths from $10$ to $90~\mathrm{mm}$, the upper boundary is set by the $1900~\mathrm{K}$ upper limit of the lithium property table. For the $140~\mathrm{mm}$ flat, the capillary criterion is reached first. With a $1.00~\mathrm{mm}$ wall, the last accepted points retain capillary-pressure indicators of $0.80~\mathrm{kPa}$ at $30~\mathrm{km}$ and approximately $0.03~\mathrm{kPa}$ at $50~\mathrm{km}$; the indicator is negative at the next Mach-number increment.

The resulting upper boundaries are listed in Table~\ref{tab:tzm-envelope}. For example, at $30~\mathrm{km}$ and $L_f=60~\mathrm{mm}$, the accepted range extends to Mach~$12.0$ for C-103 and TZM, compared with Mach~$8.5$ for the corresponding IN718 wall. At $50~\mathrm{km}$ and $L_f=140~\mathrm{mm}$, the corresponding values are Mach~$18.7$ and $12.1$. Although the sampled C-103 and TZM operating boundaries coincide, their wall temperatures differ; the common boundary should therefore not be interpreted as identical thermal or structural performance.

\begin{table}[t]
    \caption{Highest accepted Mach number for C-103/lithium and TZM/lithium at a $10~\mu\mathrm{m}$ pore radius. The two materials and both sampled wall thicknesses give the same upper boundaries at the Mach-number resolution of $0.1$.}
      \label{tab:tzm-envelope}
  \centering
  \begin{tabular}{lcc}
    \toprule
    $L_f$ (mm) & $30~\mathrm{km}$ & $50~\mathrm{km}$ \\
    \midrule
    10  &  8.9 & 11.1 \\
    30  & 10.5 & 13.8 \\
    60  & 12.0 & 16.1 \\
    90  & 13.0 & 17.7 \\
    140 & 13.8 & 18.7 \\
    \bottomrule
  \end{tabular}
\end{table}

\FloatBarrier
\subsubsection{Thermal tradeoffs in heat pipe geometry}
\label{sec:design-handoff}
\begin{figure}[!htbp]
  \centering
  \includegraphics[width=0.9\linewidth]{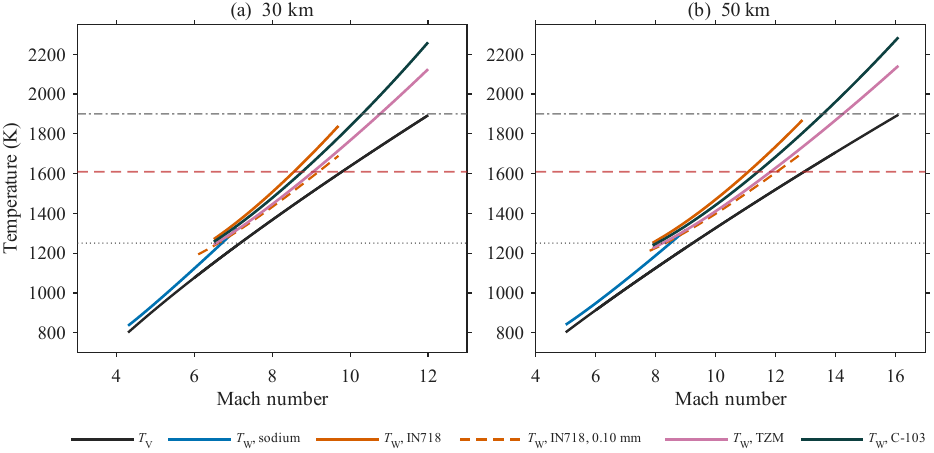}
    \caption{Calculated reference vapor temperature and maximum outer-wall temperature for $L_f=60~\mathrm{mm}$ at (a) $30~\mathrm{km}$ and (b) $50~\mathrm{km}$. Wall and working-fluid combinations are identified in the legend; the wall thickness is $1.00~\mathrm{mm}$ unless otherwise indicated.}
      \label{Fig9}
\end{figure}

The temperature distributions in Fig.~\ref{Fig9} help explain the relative positions of the operating regions. For the same geometry and flight condition, the external heat-balance approximation uses $T_{V0}$ as the temperature in the heating and radiation terms. At $30~\mathrm{km}$, $L_f=60~\mathrm{mm}$, and a $1.00~\mathrm{mm}$ wall, IN718/sodium satisfies the screening criteria from Mach~$4.3$ to $7.1$. Over this interval, $T_V$ increases from $801$ to $1239~\mathrm{K}$ and the maximum wall temperature increases from $835$ to $1323~\mathrm{K}$. IN718/lithium is accepted from Mach~$6.5$ to $8.5$. Its maximum wall temperature rises from $1599~\mathrm{K}$ at Mach~$8.5$ to $1618~\mathrm{K}$ at Mach~$8.6$, crossing the prescribed cutoff. In the overlap region, the two cases have the same calculated reference vapor temperatures of $1152~\mathrm{K}$ at Mach~$6.5$ and $1225~\mathrm{K}$ at Mach~$7.0$.

For the same geometry at $30~\mathrm{km}$, TZM/lithium satisfies the screening criteria through Mach~$12.0$, where $T_V=1893~\mathrm{K}$ and $T_{W,\max}=2125~\mathrm{K}$. At Mach~$12.1$, the heat-balance root lies outside the specified lithium property range and is not classified by the present screen.

At $50~\mathrm{km}$, the accepted regions extend to higher Mach numbers. The sodium solution remains within its property range at the upper sampled Mach number of $9$, with $T_V=1227~\mathrm{K}$. IN718/lithium crosses its wall-temperature cutoff between Mach~$11.0$ ($T_{W,\max}=1597~\mathrm{K}$) and Mach~$11.1$ ($1610~\mathrm{K}$). TZM/lithium remains accepted through Mach~$16.1$, where $T_V=1896~\mathrm{K}$ and $T_{W,\max}=2142~\mathrm{K}$. C-103 reaches the same sampled boundary, but its maximum wall temperature is $2285~\mathrm{K}$, approximately $143~\mathrm{K}$ above the TZM value.

Wall thickness has its clearest effect when the outer-wall temperature criterion controls the operating boundary. At Mach~$8$, $30~\mathrm{km}$, and $L_f=60~\mathrm{mm}$, the calculated reference vapor temperature is $1367~\mathrm{K}$. The maximum IN718 wall temperatures are $1432$ and $1507~\mathrm{K}$ for wall thicknesses of $0.10$ and $1.00~\mathrm{mm}$, respectively. The corresponding wall-to-vapor temperature differences are $65$ and $140~\mathrm{K}$. A $1.00~\mathrm{mm}$ TZM wall reaches $1446~\mathrm{K}$, or $79~\mathrm{K}$ above the reference vapor temperature.

The thinner IN718 wall remains below the prescribed cutoff at Mach~$9.1$ ($1596~\mathrm{K}$), but exceeds it at Mach~$9.2$ ($1611~\mathrm{K}$). At Mach~$9$, the thicker IN718 wall reaches approximately $1696~\mathrm{K}$, compared with $1601~\mathrm{K}$ for TZM at the same thickness. The wall conduction resistance therefore has a substantial effect on the temperature-based classification even though the external heat-balance approximation gives the same reference vapor temperature.

\begin{figure}[!htbp]
  \centering
  \includegraphics[width=0.9\linewidth]{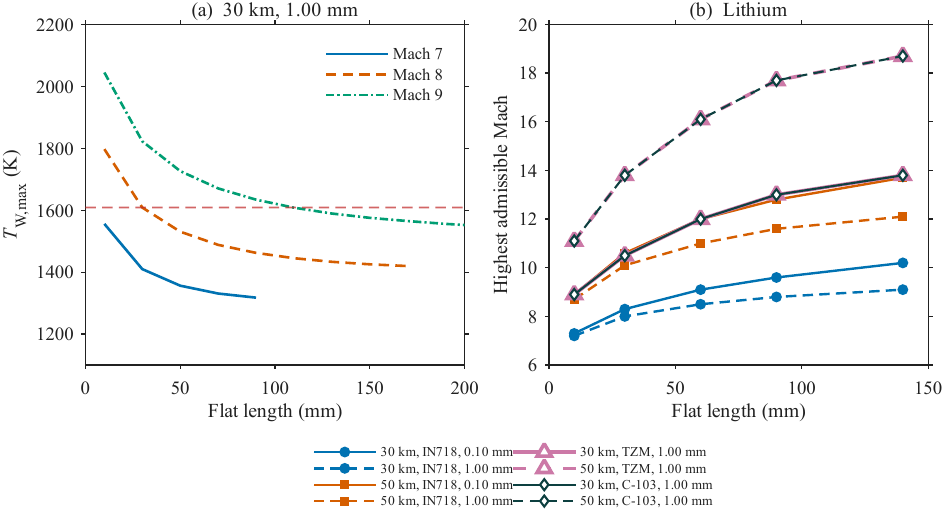}
    \caption{Effect of flat length on the analytical heat-pipe screening results for a $10~\mu\mathrm{m}$ pore radius: (a) maximum outer-wall temperature for IN718/lithium at $30~\mathrm{km}$ with a $1.00~\mathrm{mm}$ wall, where the dashed line marks the $1609~\mathrm{K}$ cutoff; and (b) highest accepted Mach number for the material, wall-thickness, and altitude combinations identified in the legend.}
  \label{Fig10}
\end{figure}

Fig.~\ref{Fig10} illustrates the competing effects of flat length and wall thickness. At $30~\mathrm{km}$ with a $1.00~\mathrm{mm}$ IN718 wall, the Mach~$7$ maximum wall temperature decreases from approximately $1560~\mathrm{K}$ at $L_f=10~\mathrm{mm}$ to $1320~\mathrm{K}$ at $L_f=90~\mathrm{mm}$. For Mach~$8$ and $9$, the temperature curves cross the prescribed $1609~\mathrm{K}$ cutoff at flat lengths of approximately $30$ and $110~\mathrm{mm}$, respectively. A longer heat pipe can therefore satisfy the temperature criterion at a higher Mach number, although the additional benefit becomes smaller at larger lengths.

The geometric cost is illustrated using the wall-area proxy $b_{\mathrm{wall}}L_t$. At $50~\mathrm{km}$ and $L_f=140~\mathrm{mm}$, the $0.10~\mathrm{mm}$ IN718 wall reaches Mach~$13.7$ with a proxy value of $14.4~\mathrm{mm^2}$, whereas the $1.00~\mathrm{mm}$ wall reaches Mach~$12.1$ with a proxy value of $144~\mathrm{mm^2}$. TZM at the latter thickness and length reaches Mach~$18.7$.

The proxy is proportional to wall mass only when material density, width, and the relevant geometric factors are fixed; it is not a direct mass comparison between IN718, C-103, and TZM. The thermal benefit of the $0.10~\mathrm{mm}$ wall must also be considered alongside its structural adequacy. The TZM curves are shown for the $1.00~\mathrm{mm}$ wall because both sampled thicknesses give the same upper Mach boundary at the resolution of the sweep.

\begin{figure}[!htbp]
  \centering
  \includegraphics[width=0.9\linewidth]{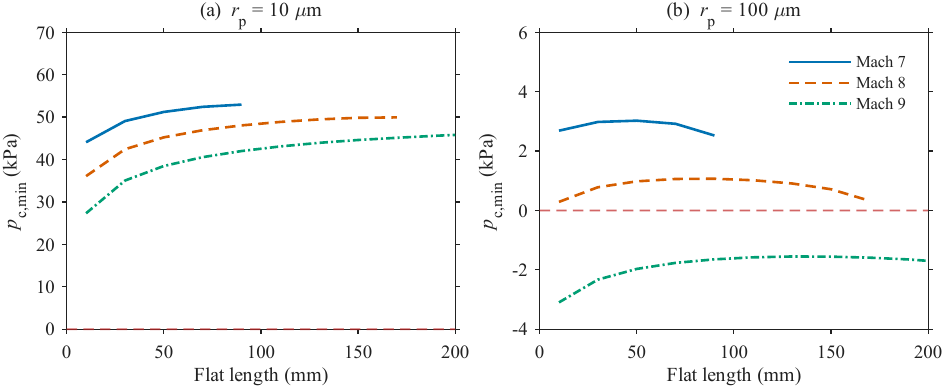}
    \caption{Minimum capillary-pressure indicator for IN718/lithium at $30~\mathrm{km}$ with a $1.00~\mathrm{mm}$ wall: (a) $r_p=10~\mu\mathrm{m}$ and (b) $r_p=100~\mu\mathrm{m}$. Wick permeability is held fixed in both calculations; line styles denote the flight Mach numbers.}
    \label{Fig11}
\end{figure}

Fig.~\ref{Fig11} examines the sensitivity to pore radius while retaining the same prescribed permeability for $r_p=10$ and $100~\mu\mathrm{m}$. For the $100~\mu\mathrm{m}$ case at $30~\mathrm{km}$ with a $1.00~\mathrm{mm}$ wall, the minimum capillary-pressure indicator remains positive at Mach~$7$ and $8$ over the plotted solutions, but becomes negative at Mach~$9$ for every solved length. The Mach~$9$ values range from approximately $-1.6$ to $-3.1~\mathrm{kPa}$. Reducing the pore radius to $10~\mu\mathrm{m}$ raises the corresponding Mach~$9$ indicators to approximately $27$--$46~\mathrm{kPa}$, while leaving the calculated temperatures essentially unchanged. Under this prescribed parameter change, the capillary criterion is relaxed and the wall-temperature cutoff becomes more influential in the classification. Because permeability is held fixed, this comparison isolates a model sensitivity and does not represent a comparison between two demonstrated wick designs.

The analytical maps identify three factors that bound the calculated operating regions: the working-fluid property interval, the prescribed wall-temperature cutoff, and the capillary-pressure criterion. Sodium and lithium have overlapping accepted temperature ranges near $1200~\mathrm{K}$ for the conditions examined. For IN718/lithium, a thinner wall or a longer radiating surface delays the wall-temperature cutoff. With C-103 or TZM, the upper boundary is instead associated with the lithium property range for the shorter flats and with the capillary criterion for the longest flat.

These results identify the material and geometric tradeoffs to be examined in greater detail. The coupled simulations that follow assess how heat redistribution affects the wall-temperature field, stress, and deformation under the modeled aerothermal loading. Material compatibility, structural life, and operation outside the prescribed property ranges remain beyond the present screening assessment.

\subsection{Coupled FTSI Simulation}
\begin{figure}[!htbp]
    \centering
\includegraphics[width=0.7\linewidth]{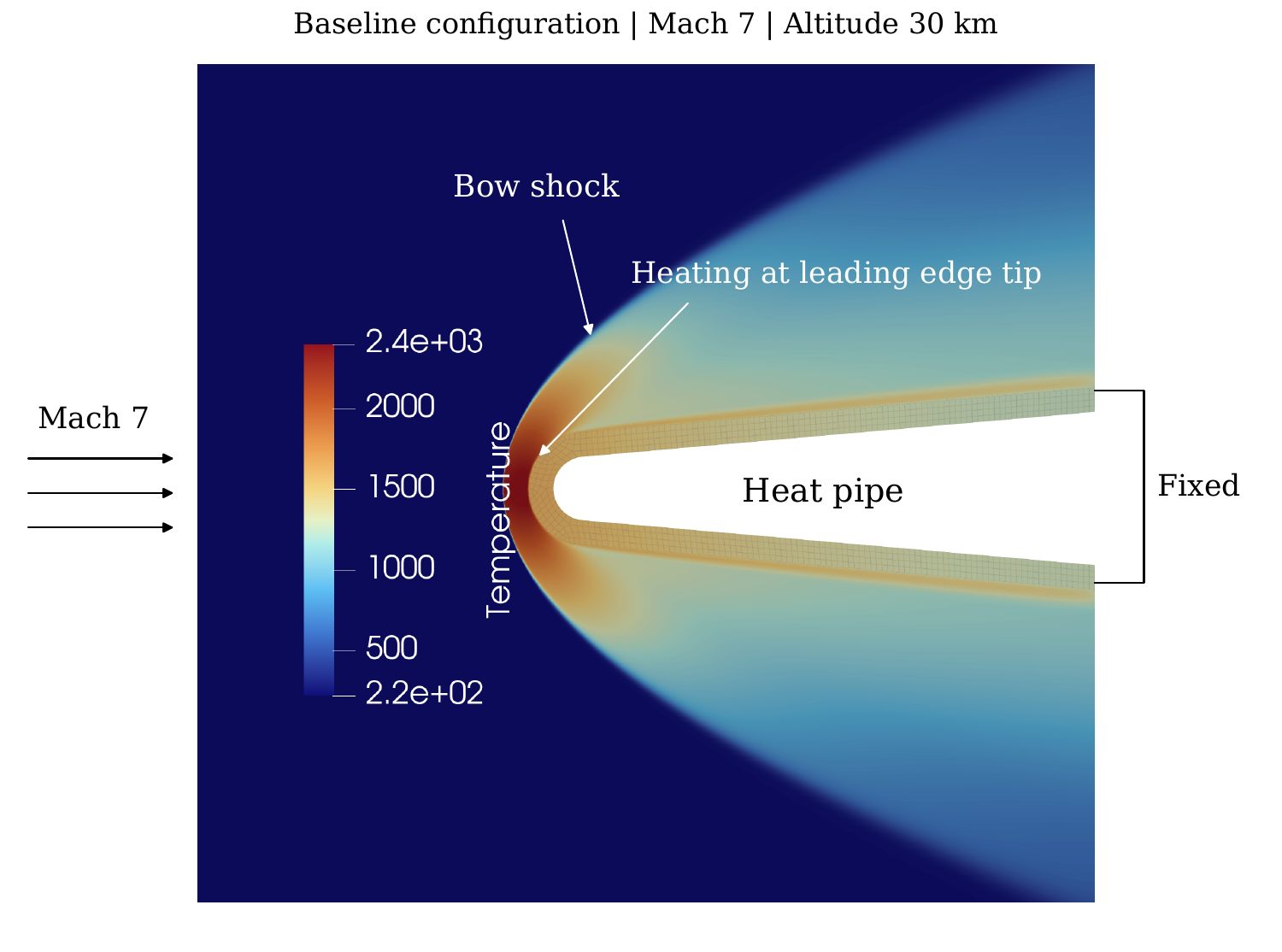}
    \caption{Representative coupled-simulation temperature field for the baseline configuration at Mach 7 and 30 km, showing bow-shock structure and peak heating near the stagnation line.}
    \label{Fig12}
\end{figure}

Following the analytical screening in Sec.~\ref{sec:analytical_design_map}, we use the coupled fluid--thermal--structural interaction (FTSI) model to examine how internal heat transport changes the temperature and deformation of a two-dimensional wedge-type leading edge. The wall is made of C-103, with lithium as the working fluid and molybdenum as the wick material. Fig.~\ref{Fig12} shows the bow shock and the hot gas adjacent to the rounded nose for the Mach~7 baseline. The solid is fixed at the aft end, and its inner and outer surfaces deform in response to the aerothermal loads. The fluid mesh remains fixed during the coupled march, as described in Sec.~\ref{sec:ftsi_framework}.

All coupled simulations use freestream conditions at an altitude of $30\,\mathrm{km}$, and the solid is initialized at the freestream temperature. At Mach~5 and Mach~7, we isolate the effect of internal heat redistribution by comparing matched configurations with heat-pipe transport enabled and disabled. Table~\ref{tab:solid_properties} gives the nominal leading-edge dimensions and the C-103 properties, which are held constant throughout the simulations.
\begin{table}[H]
\caption{Material properties and geometric parameters of the nominal C-103 leading edge.}
\label{tab:solid_properties}
\centering
\resizebox{\linewidth}{!}{\begin{tabular}{lcccccccc}
\hline
\textbf{Parameter} & $\rho$ & $k$ & $c_p$ & $E$ & $r_\text{tip}$ & $L_\text{f}$ & $\phi_\text{half}$ & $\alpha$ \\
\hline
\textbf{Value} & $8870~\dfrac{\text{kg}}{\text{m}^3}$ & $41.9 ~\text{W}/(\text{m}\cdot\text{K})$ & $340~\text{J}/(\text{kg}\cdot\text{K})$ & 64 GPa & $3~\text{mm}$ & $30~\text{mm}$ & $5^\circ$ & $8.1 \times 10^{-6} \, \mathrm{K}^{-1}$ \\
\hline
\end{tabular}}
\end{table}

\FloatBarrier
\subsubsection{Comparison between baseline and heat pipe cases}
\label{sec:comparison_baseline_heatpipe}
\begin{figure}[!htbp]
    \centering
    \includegraphics[width=0.9\linewidth]{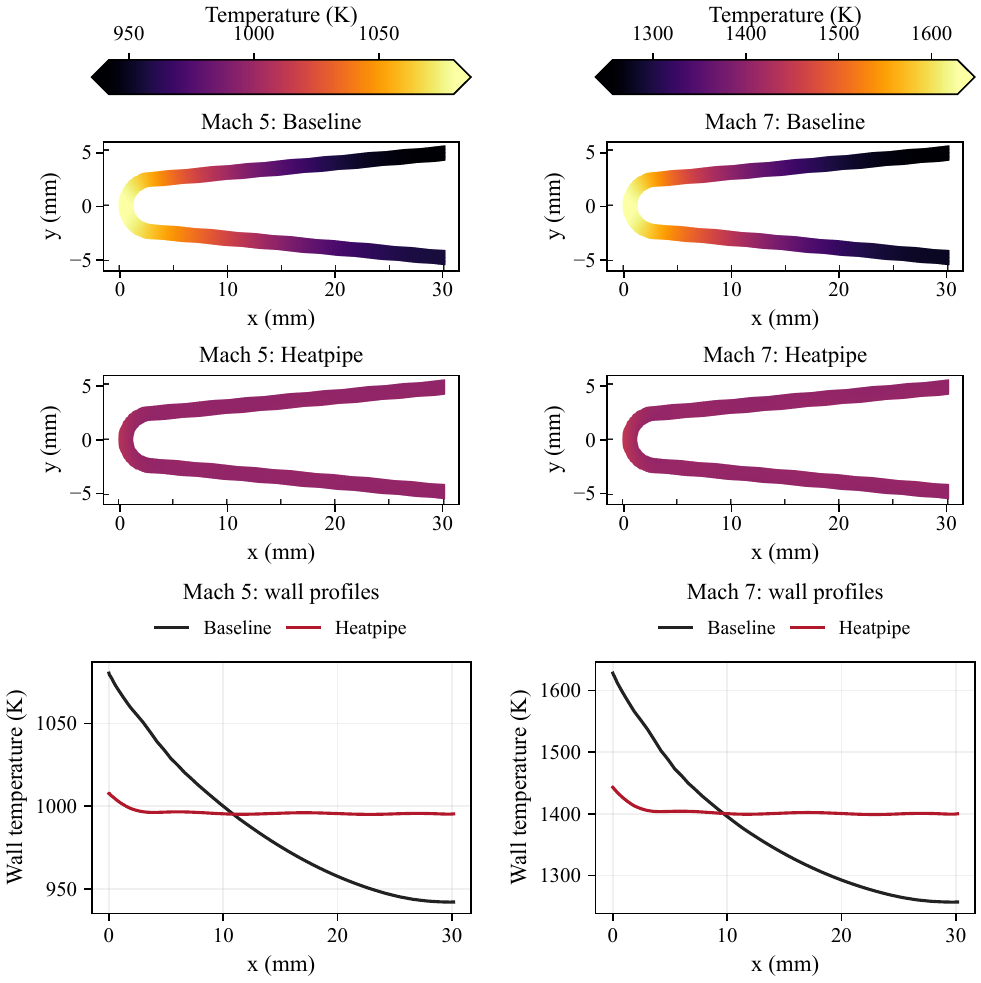}
    \caption{Solid-temperature contours and axial wall-temperature profiles at Mach~5 (left) and Mach~7 (right). The top and middle rows show the baseline and heat-pipe-cooled contours, respectively. The bottom row compares the corresponding wall-temperature profiles.}
    \label{Fig13}
\end{figure}

Fig.~\ref{Fig13} compares the wall-temperature distributions for the baseline and heat-pipe-cooled cases at Mach~5 and Mach~7. At each Mach number, the two cases share the same cavity, wall thickness, mass, mesh, and external thermal boundary model. Internal heat-pipe transport is disabled in the baseline. The Mach~5 and Mach~7 profiles are shown at solid times of $61$ and $36.7\,\mathrm{s}$, respectively. At these times, the maximum wall-temperature rate is below $3\,\mathrm{K\,s^{-1}}$. In each case, the baseline configuration exhibits a strong temperature peak near the leading-edge tip, whereas the heat-pipe-cooled configuration reduces this peak and produces a flatter axial profile. At Mach~7, the peak wall temperature falls from $1628$ to $1443\,\mathrm{K}$, a reduction of $185\,\mathrm{K}$ ($11.4\%$). At Mach~5, the peak falls from $1080$ to $1008\,\mathrm{K}$, a reduction of $72\,\mathrm{K}$ ($6.7\%$). Heat pipe cooling therefore has a larger absolute and relative effect on the peak temperature at Mach 7.

The profiles in Fig.~\ref{Fig13} show that this benefit comes from redistribution. The baseline has a hot nose and a cooler aft wall. The heatpipe produces a lower nose temperature and a more uniform and warmer downstream surface. At Mach~7, the cooled wall approaches a plateau near $1400\,\mathrm{K}$ by $x\simeq5\,\mathrm{mm}$. Near the aft end, this is about $140\,\mathrm{K}$ above the baseline temperature. The same pattern appears at Mach~5, where the cooled wall levels off near $995\,\mathrm{K}$ and the baseline falls to about $950\,\mathrm{K}$ near the aft end. These profiles are consistent with latent heat transport in the pipe. Evaporation absorbs heat near the nose, and condensation returns it to the wall farther downstream, reducing the temperature variation along the body.

From Mach~5 to Mach~7, the higher aerodynamic heat load raises the downstream temperature plateau of the cooled wall by about $400\,\mathrm{K}$. At Mach~7, the heat pipe still flattens the axial temperature profile and produces a larger reduction in the nose temperature relative to the corresponding baseline. Even with this larger reduction, the higher absolute peak temperature at Mach~7 leaves a smaller margin to the material temperature limit used in the design screening.

\begin{figure}[tbp]
\centering
\includegraphics[width=0.9\linewidth]{\detokenize{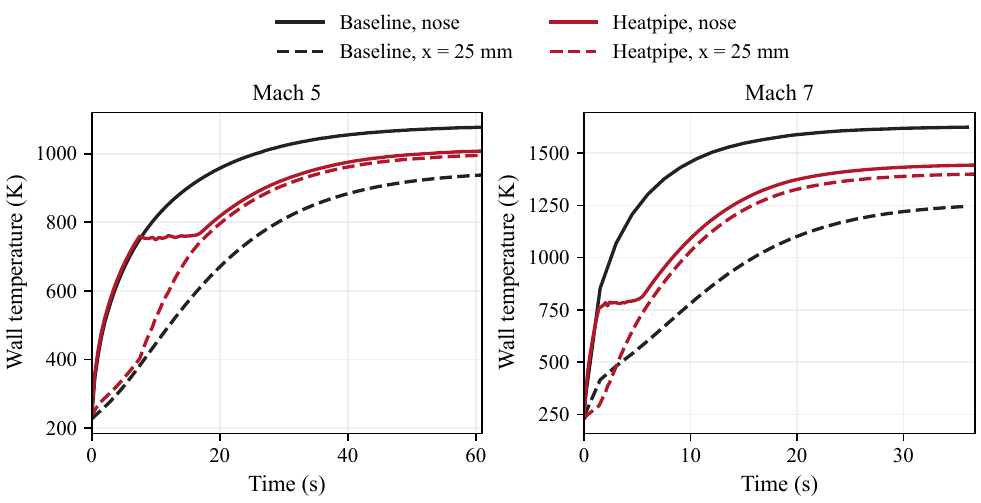}}
\caption{Wall-temperature histories for the baseline and heat-pipe-cooled cases at Mach~5 (left) and Mach~7 (right). Solid lines denote the nose and dashed lines denote the downstream station at $x=25\,\mathrm{mm}$.}
\label{Fig14}
\end{figure}

Fig.~\ref{Fig14} compares the temperature history  at the nose ($x\simeq0$ mm) and the downstream station at $x=25$ mm for both Mach numbers. Both cooled cases show a brief slowdown in nose heating near $780\,\mathrm{K}$ during the modeled onset of heat transport. The model enables transport when the maximum temperature at the heat-pipe interface reaches the prescribed threshold of $750\,\mathrm{K}$. The histories show the transient response of the solid, with the vapor and liquid states evaluated quasi-steadily at each step. Near the end of the Mach~7 histories, the temperature difference between the nose and $x=25\,\mathrm{mm}$ is about $43\,\mathrm{K}$ with heat-pipe transport and $379\,\mathrm{K}$ in the baseline. At Mach~5, the difference between the same two stations is about $13\,\mathrm{K}$ with heat-pipe transport and more than $120\,\mathrm{K}$ in the baseline. In the baseline, the nose initially heats much faster than the downstream station. With heat-pipe transport, the downstream station warms faster than in the corresponding baseline and approaches the nose temperature. The histories thus show how the flatter axial profiles in Fig.~\ref{Fig13} develop over time.

\begin{figure}[!htbp]
\centering
\includegraphics[width=0.9\linewidth]{\detokenize{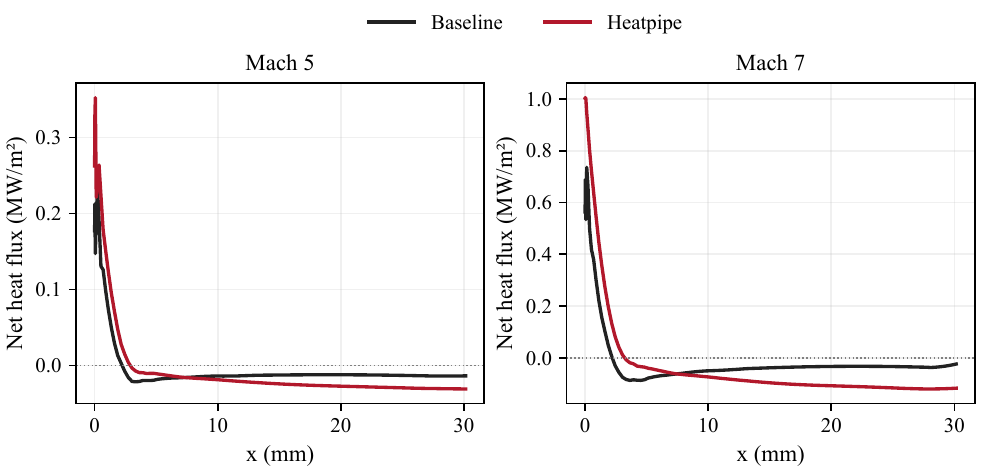}}
\caption{Net heat flux at the external wall, $q_{\mathrm{net}}=q_{\mathrm{aero}}-q_{\mathrm{rad}}$, for the baseline and heat-pipe-cooled configurations at Mach~5 (left) and Mach~7 (right). Positive flux adds heat to the solid.}
\label{Fig15}
\end{figure}

Heat carried away from the nose is returned to the wall farther downstream, where it can be rejected by radiation. In Fig.~\ref{Fig15}, the net external heat flux is into the solid near the nose and out of the solid over much of the aft wall. Over much of this aft region, the outward net flux is greater in the cooled cases, indicating a larger excess of radiative loss over local aerodynamic heating. At Mach~7, the peak aerodynamic heat flux rises from about $1.09$ to $1.23\,\mathrm{MW\,m^{-2}}$ as the nose cools. The cooler nose receives more heat from the flow, while the pipe carries absorbed heat downstream. The axial variation of the aerodynamic contribution is examined separately in Fig.~\ref{Fig30}.

\begin{figure}[!htbp]
\centering
\includegraphics[width=0.9\linewidth]{\detokenize{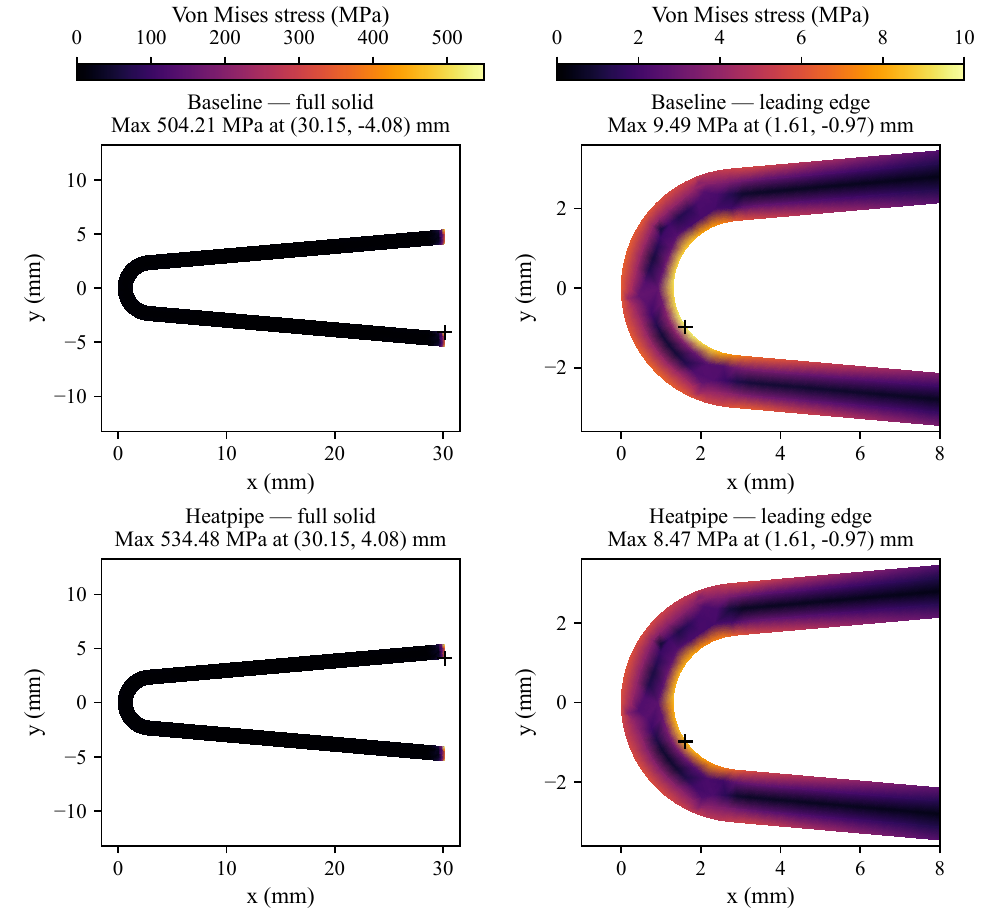}}
\caption{ Mach 5 von Mises stress contours: baseline in the top row and heat pipe in the bottom row; full-solid views are on the left and leading-edge views on the right. Each column uses its own stress scale.}
\label{Fig16}
\end{figure}

Redistributing heat along the body also changes where thermal stresses develop. The Mach~5 contours in Fig.~\ref{Fig16} distinguish the local stress field at the nose from the concentration at the fixed aft support. The aft restraint limits thermal expansion and produces a strong local stress concentration. At Mach~5, enabling heat-pipe transport increases the maximum von Mises stress at the support from $504.2$ to $534.5\,\mathrm{MPa}$. Within the first $6\,\mathrm{mm}$ of the nose, the maximum instead decreases from about $9.5$ to $8.5\,\mathrm{MPa}$. The leading-edge field contains higher stress near the outer and inner boundaries, separated by a lower-stress band through the solid. The same pattern appears at Mach~7, where the support maximum increases from $741.9$ to $836.5\,\mathrm{MPa}$ and the nose-region maximum falls from about $14.8$ to $12.3\,\mathrm{MPa}$. Under the prescribed aft restraint, cooling the nose therefore relieves local stress there while increasing the stress concentration at the support.

The equivalent stresses presented in this study are nodal values. The thermoelastic solver calculates the in-plane principal Cauchy stresses \(s_1\) and \(s_2\) at the integration points, extrapolates them to the element nodes, and averages contributions from adjacent elements with equal weights. The out-of-plane Cauchy stress \(\sigma_{zz}\) is reconstructed at the \(2\times2\) Gauss points using the finite-strain plane-strain St. Venant constitutive law. Its four integration-point values are averaged within each element, and the element means are then averaged with equal weights over the elements sharing each node. Nodal von Mises stress is calculated from the exported \(s_1,s_2\) and the recovered \(\sigma_{zz}\). Thus, the plotted equivalent stress combines extrapolated in-plane principal stresses with a directly averaged out-of-plane stress.

\begin{figure}[!htbp]
\centering
\includegraphics[width=0.9\linewidth]{\detokenize{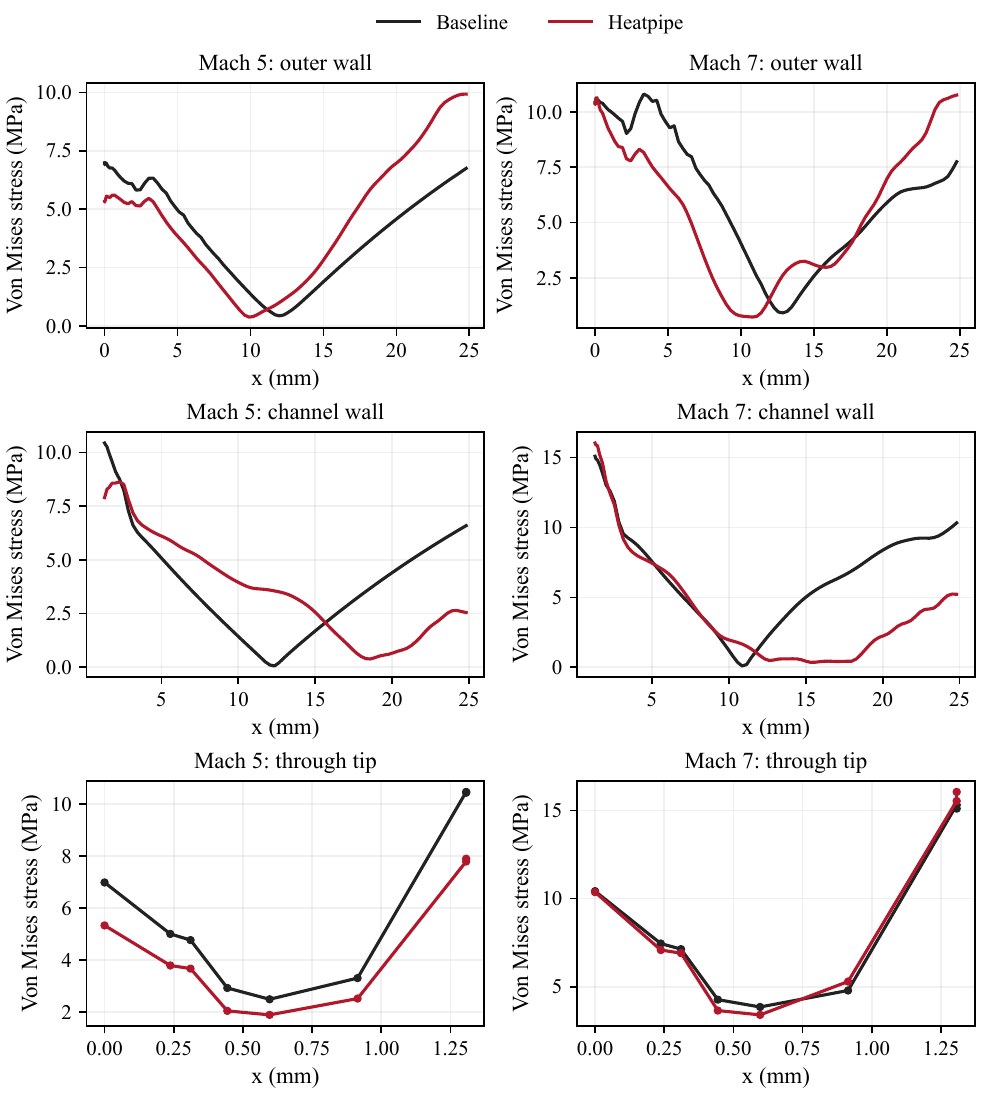}}
\caption{Regional stress distributions at Mach 5 (left) and Mach 7 (right).}
\label{Fig17}
\end{figure}

Fig.~\ref{Fig17} compares the equivalent stress along the outer wall, the channel wall, and a path through the solid tip at both Mach numbers. Along the outer wall, stress decreases from the nose to a minimum between $x=10$ and $12\,\mathrm{mm}$, then rises downstream. Heat-pipe cooling generally lowers the stress on the forward wall and raises it farther aft, where the wall is warmer. In the inner wall, stress is highest near the channel entrance, decreases to an interior minimum, and rises again downstream. Across the solid tip, stress falls toward the interior before increasing toward the inner boundary. The results indicate that cooling generally lowers these forward stresses, even though the fixed-support maximum increases.

\begin{figure}[!htbp]
\centering
\includegraphics[width=0.9\linewidth]{\detokenize{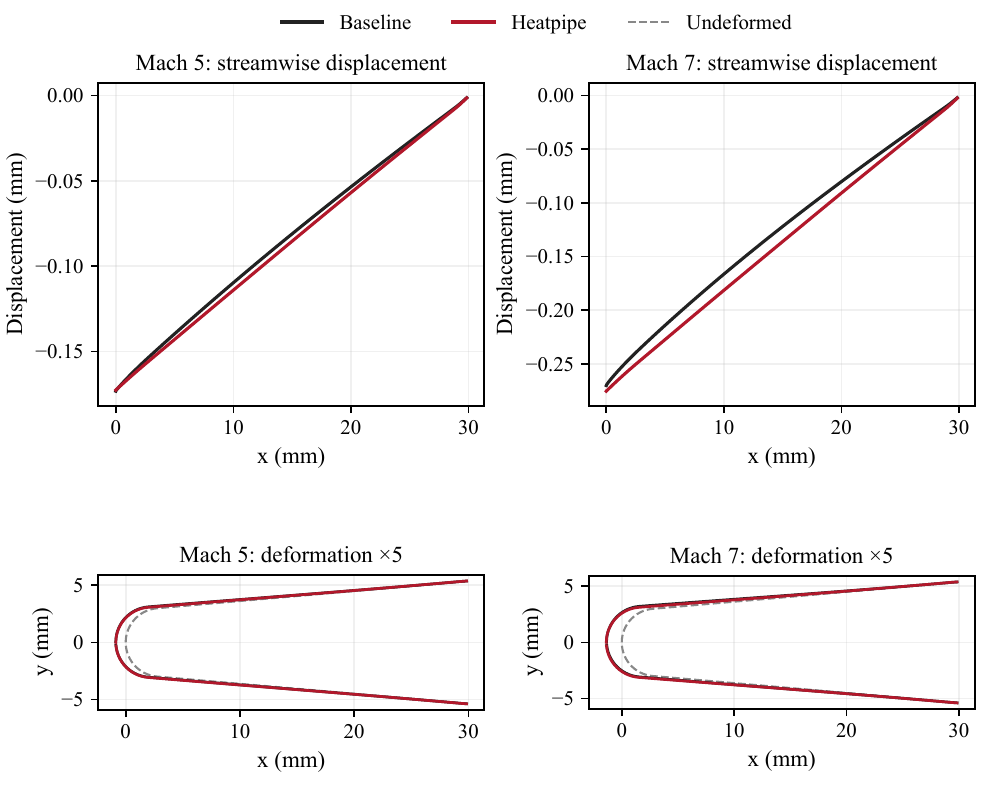}}
\caption{Streamwise displacement and deformed wall outlines at Mach~5 (left) and Mach~7 (right). The displacement plotted in the top row is shown at its computed scale. The deformation in the bottom-row outlines is magnified by a factor of five.}
\label{Fig18}
\end{figure}

Fig.~\ref{Fig18} combines streamwise displacement and the deformed wall outlines. Heat-pipe transport has a much smaller relative effect on the maximum displacement than on the peak wall temperature. At Mach~5, the maximum displacement changes from $0.1734$ to $0.1737\,\mathrm{mm}$ when transport is enabled. At Mach~7, it changes from $0.2703$ to $0.2760\,\mathrm{mm}$. With the aft end fixed, the upstream motion of the nose reflects thermal expansion accumulated along the body. Cooling reduces the local thermal strain near the nose, while warming farther aft sustains the overall expansion. This explains why the maximum displacement changes little even as the peak wall temperature falls substantially. Thermal protection at the nose and structural relief at the support are therefore separate design objectives.

\begin{figure}[tbp]
\centering
\includegraphics[width=0.9\linewidth]{\detokenize{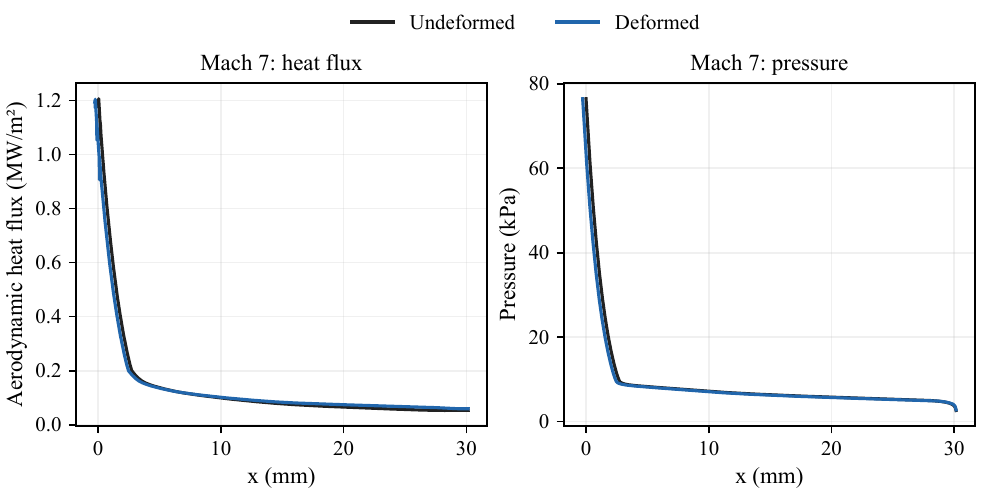}}
\caption{Mach 7 surface aerodynamic heat flux and pressure on undeformed and deformed meshes with the same prescribed wall temperature.}
\label{Fig19}
\end{figure}

The scaled deformation plot in Fig.~\ref{Fig18} shows that the thermal expansion changes the leading edge external geometry. At Mach~7, the nose moves upstream by about $0.27\,\mathrm{mm}$, equivalent to $0.9\%$ of the nominal body length. The wedge half-angle decreases from $5^\circ$ to about $4.9^\circ$. To isolate the aerodynamic effect of the shape change, we impose the same wall-temperature profile on the undeformed and deformed meshes at Mach~7. Fig.~\ref{Fig19} compares the resulting upper-surface heat flux and pressure. The peak heat flux changes by less than $0.2\%$, the peak pressure by about $0.01\%$, and the integrated wetted-wall drag by $0.30\%$. The close agreement at fixed wall temperature supports the fixed-fluid-mesh approximation for the nominal Mach~7 geometry and thermal state tested here. Two-way pressure-displacement coupling requires mesh motion and repeated flow-solid updates, which increase computational cost.

\FloatBarrier
\subsubsection{Effect of Geometric Modifications}
\label{sec:diff_geometry}
We examine two families of geometries to assess how the available surface for heat rejection and the conduction path from the nose to the channel affect the thermal and structural response. In the length family, the body and heat pipe are extended together at fixed nose radius and wedge angle. Extending the wedge increases both the external surface area and the aft half-height. In the tip family, the external body remains 30.15 mm long while the channel entrance moves downstream. The tip standoff is the axial distance from the nose to the channel entrance. Moving the entrance aft increases this distance and shortens the heat pipe, while the local wall-to-channel gap remains about $1.30\,\mathrm{mm}$. The trends in each family therefore reflect the combined effects of the associated geometry changes.

\begin{figure}[!htbp]
\centering
\includegraphics[width=0.9\linewidth]{\detokenize{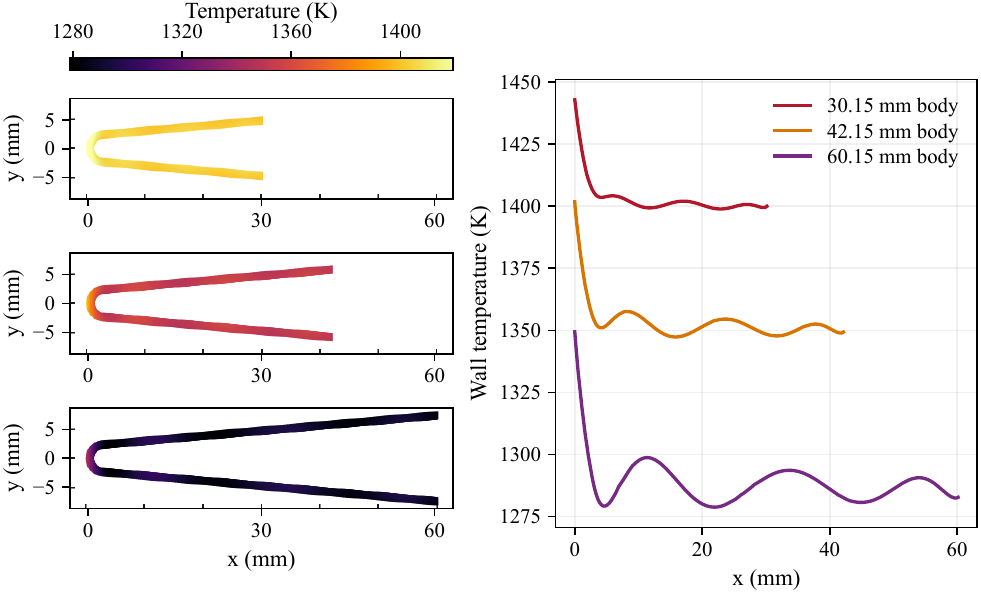}}
\caption{Mach~7 solid-temperature contours (left) and wall-temperature profiles (right) for the length family. From top to bottom, the contours show body lengths of $30.15$, $42.15$, and $60.15\,\mathrm{mm}$, respectively.}
\label{Fig20}
\end{figure}

\begin{figure}[!htbp]
\centering
\includegraphics[width=0.9\linewidth]{\detokenize{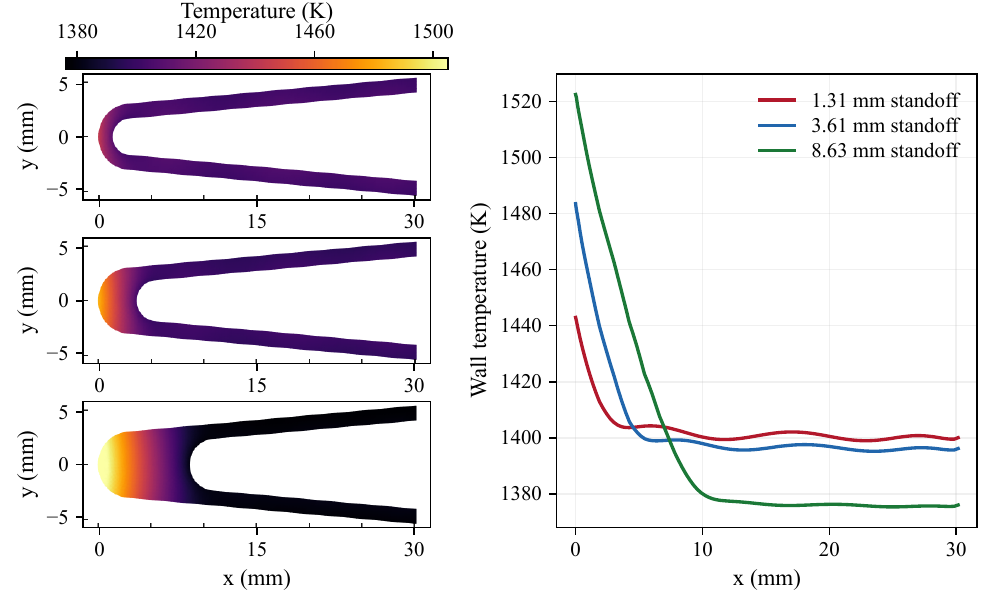}}
\caption{Mach~7 solid-temperature contours (left) and upper-wall temperature profiles (right) for the tip-standoff family. From top to bottom, the contours show standoffs of $1.31$, $3.61$, and $8.63\,\mathrm{mm}$ on the same $30.15\,\mathrm{mm}$ external body.}
\label{Fig21}
\end{figure}

The two geometry changes have opposite effects on the peak wall temperature. As the body and heat pipe are extended, the peak falls from $1443$ to $1402$ and $1349\,\mathrm{K}$, and the downstream profiles fluctuate about lower temperature levels (Fig.~\ref{Fig20}). The reduction is consistent with heat rejection over a larger radiating surface. Moving the channel entrance aft raises the peak temperature to $1484$ and $1523\,\mathrm{K}$ and lowers the corresponding aft-wall temperatures to about $1396$ and $1376\,\mathrm{K}$ (Fig.~\ref{Fig21}). The hot region also extends farther downstream, consistent with the longer path for heat to conduct through the solid before reaching the channel.

The spatial oscillations in the downstream wall-temperature profiles become more pronounced as the body is extended (Fig.~\ref{Fig20}). The longer configurations use a thin inner-wall element layer absent from the nominal mesh, and the heat-pipe model can switch off transport at a solid substep when the maximum interface temperature falls below the activation threshold. The sensitivity of the spatial oscillations to these two features remains unresolved.

\begin{figure}[!htbp]
\centering
\includegraphics[width=0.9\linewidth]{\detokenize{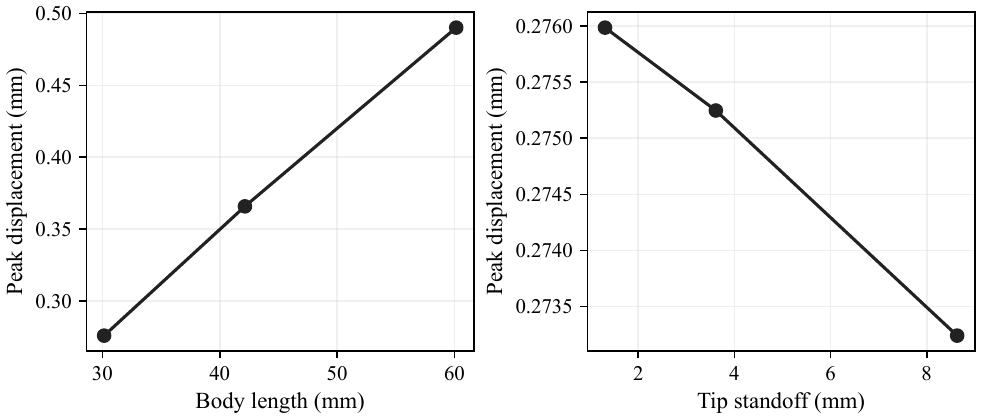}}
\caption{Maximum displacement for the length and tip-standoff families.}
\label{Fig22}
\end{figure}

\begin{figure}[!htbp]
\centering
\includegraphics[width=0.9\linewidth]{\detokenize{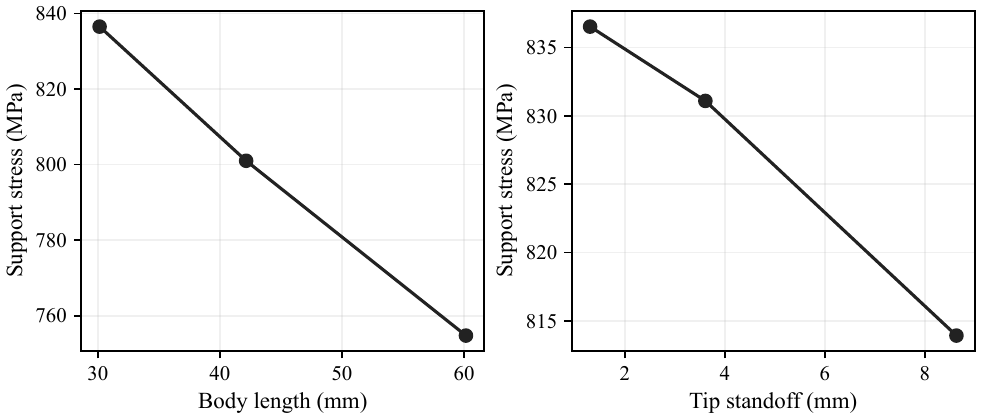}}
\caption{Equivalent-stress maxima at the fixed support for the length and tip-standoff families.}
\label{Fig23}
\end{figure}

Fig.~\ref{Fig22} shows that body length has a stronger influence on displacement than tip standoff. Maximum displacement increases from 0.2760 to 0.3659 and 0.4902 mm across the length family, despite lower mean temperatures. The increase in displacement is consistent with thermal expansion accumulating over a greater body length, even at lower temperatures. In the standoff family, where the external body length is fixed, the maximum displacement changes only slightly, from $0.2760$ to $0.2752$ and $0.2732\,\mathrm{mm}$ as the channel entrance moves aft. The maximum von Mises stress at the fixed support falls from $836.5$ to $801.0$ and $754.7\,\mathrm{MPa}$ as the body is extended (Fig.~\ref{Fig23}). Increasing tip standoff gives smaller reductions from the same nominal value, to $831.1$ and $813.9\,\mathrm{MPa}$. The length comparison therefore shows two distinct structural effects. The longer bodies undergo greater overall displacement and develop lower local equivalent stress at the fixed support.

\begin{figure}[tbp]
\centering
\includegraphics[width=0.9\linewidth]{\detokenize{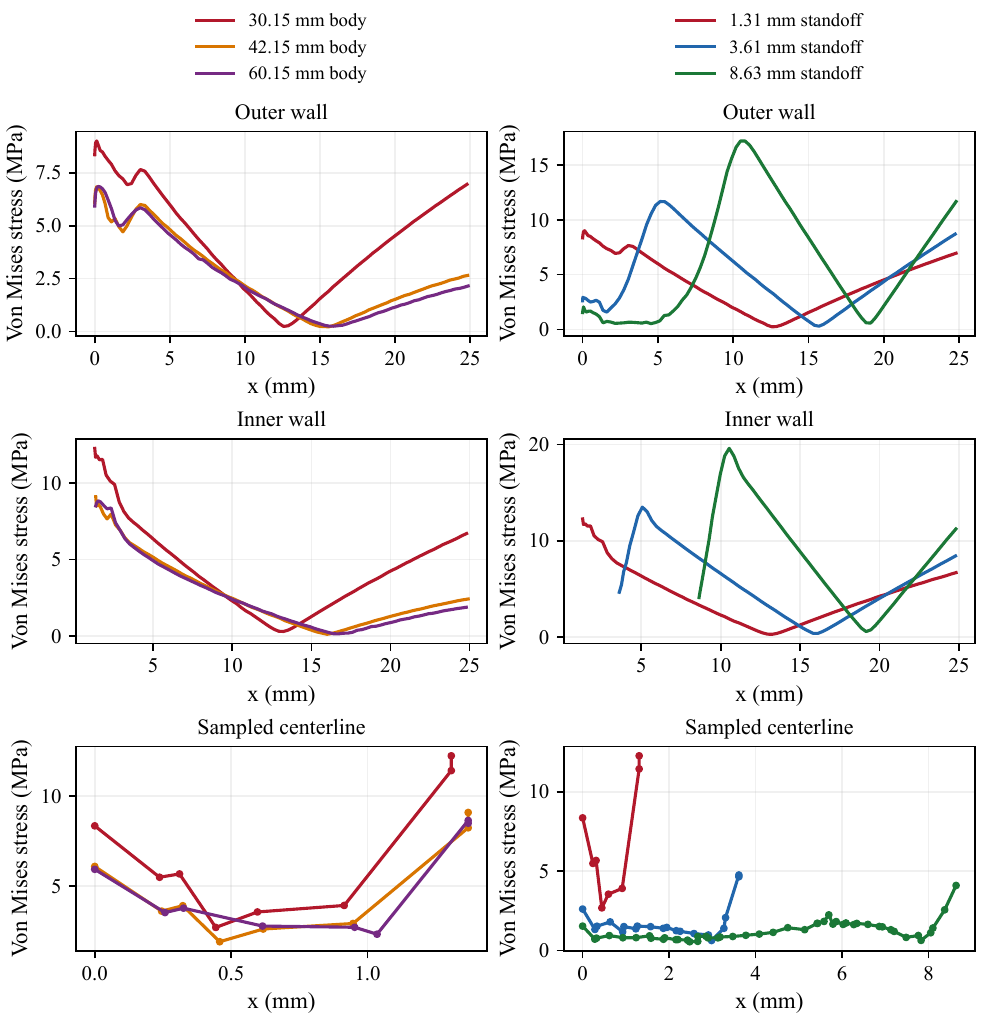}}
\caption{Outer-wall, inner-wall, and sampled through-tip stress profiles for the length family (left) and tip-standoff family (right). Wall paths are restricted to the first 25 mm.}
\label{Fig24}
\end{figure}

Fig.~\ref{Fig24} compares the von Mises stress along the outer wall, the inner wall, and the sampled centerline through the solid tip. For the longer bodies, the stresses along both wall paths are lower near the nose and near the downstream end of the sampled interval at $x=25\,\mathrm{mm}$. Increasing tip standoff shifts the inner-wall stress concentration near the channel entrance downstream. Across the three cases, this local maximum rises from $12.3$ to $13.8$ and $19.8\,\mathrm{MPa}$, with peak locations of $x=1.31$, $5.06$, and $10.53\,\mathrm{mm}$, respectively. The longer through-tip paths also reveal that a smaller stress immediately at the nose can coexist with greater stress near the channel entrance.

For design selection, a longer heatpipe-equipped body offers lower temperatures but requires a larger displacement allowance. Relative to the nominal $30.15\,\mathrm{mm}$ body, the $60.15\,\mathrm{mm}$ body lowers the peak temperature by about $94\,\mathrm{K}$ and increases the maximum displacement by about $78\%$. Increasing tip standoff raises the nose temperature and shifts the inner-wall stress concentration aft, with little change in maximum displacement. The evaporator loads in Fig.~\ref{Fig29} help explain these different outcomes: the longer bodies transport more heat, while less heat reaches the evaporator as the standoff increases.
\subsubsection{Effect of angle of attack}
\begin{figure}[tbp]
\centering
\includegraphics[width=0.9\linewidth]{\detokenize{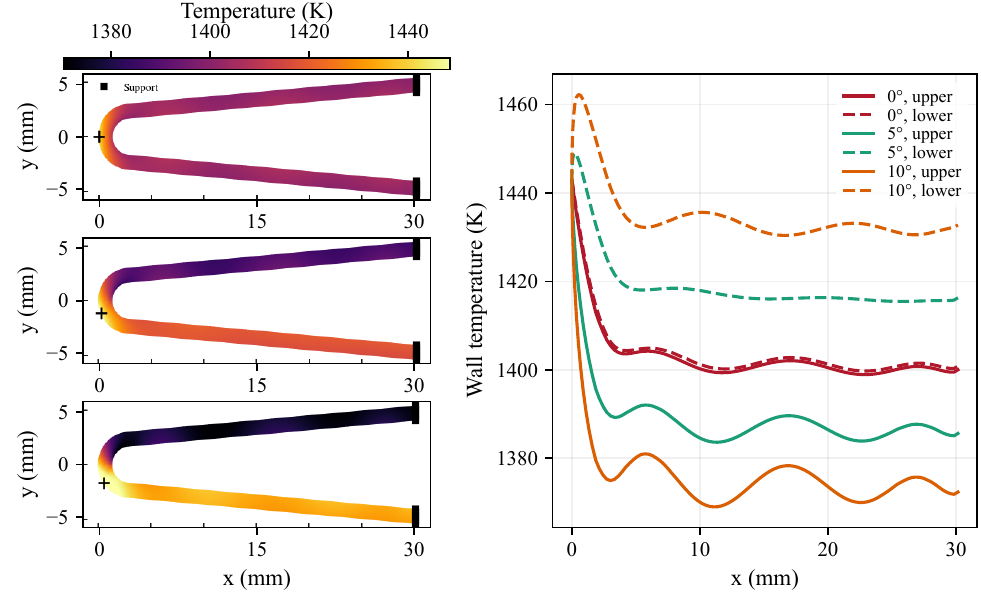}}
\caption{Solid-temperature contours (left) and wall-temperature profiles (right) for the nominal Mach~7 body. From top to bottom, the contours correspond to incidences of $0^\circ$, $5^\circ$, and $10^\circ$. Solid and dashed curves denote the upper and lower walls, respectively.}
\label{Fig25}
\end{figure}

We examine the nominal Mach~7 configuration at angles of attack of $0^\circ$, $5^\circ$, and $10^\circ$ to assess the response to asymmetric heating and pressure. The lower wall is windward at positive incidence. Fig.~\ref{Fig25} shows relatively small axial temperature variations along the downstream part of each flank and an increasing temperature difference between the flanks as incidence rises. The peak wall temperature increases from $1443$ to $1449$ and $1462\,\mathrm{K}$ across the three cases and occurs on the forward windward wall at positive incidence. At $x=25\,\mathrm{mm}$, the temperature difference between the lower and upper walls increases from about $0.8$ to $29.6$ and $58.2\,\mathrm{K}$. Incidence thus changes the temperature difference across the body more strongly than it changes the overall peak.

\begin{figure}[!htbp]
\centering
\includegraphics[width=0.9\linewidth]{\detokenize{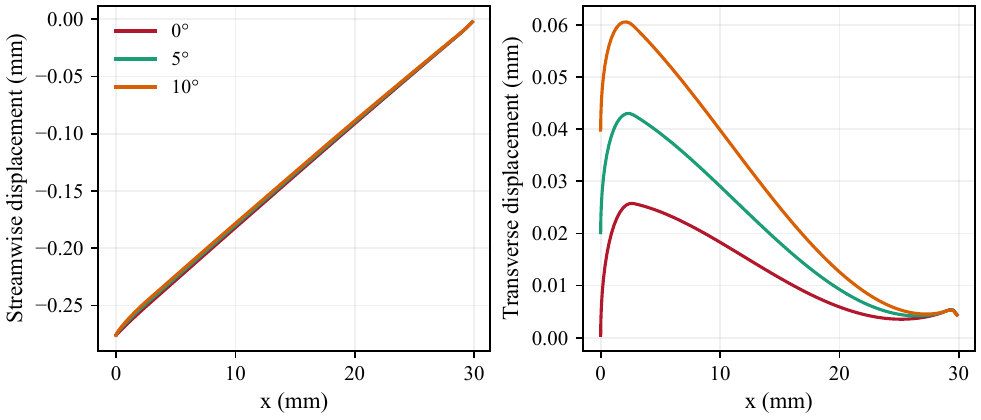}}
\caption{Signed streamwise and transverse displacement along the upper wall at Mach 7 for the three angles of attack.}
\label{Fig26}
\end{figure}

The streamwise displacement profiles in Fig.~\ref{Fig26} nearly coincide, while the transverse motion grows with incidence. The transverse displacement at the nose increases from $0.00047$ to $0.02015$ and $0.03980\,\mathrm{mm}$, and the streamwise nose displacement stays close to $-0.276\,\mathrm{mm}$. Across the same cases, the maximum displacement changes only from $0.2760$ to $0.2766$ and $0.2791\,\mathrm{mm}$. The similar streamwise profiles indicate comparable axial expansion at the three angles, while the increase in transverse motion is consistent with bending under asymmetric aerothermal loading.

\begin{figure}[!htbp]
\centering
\includegraphics[width=0.8\linewidth]{\detokenize{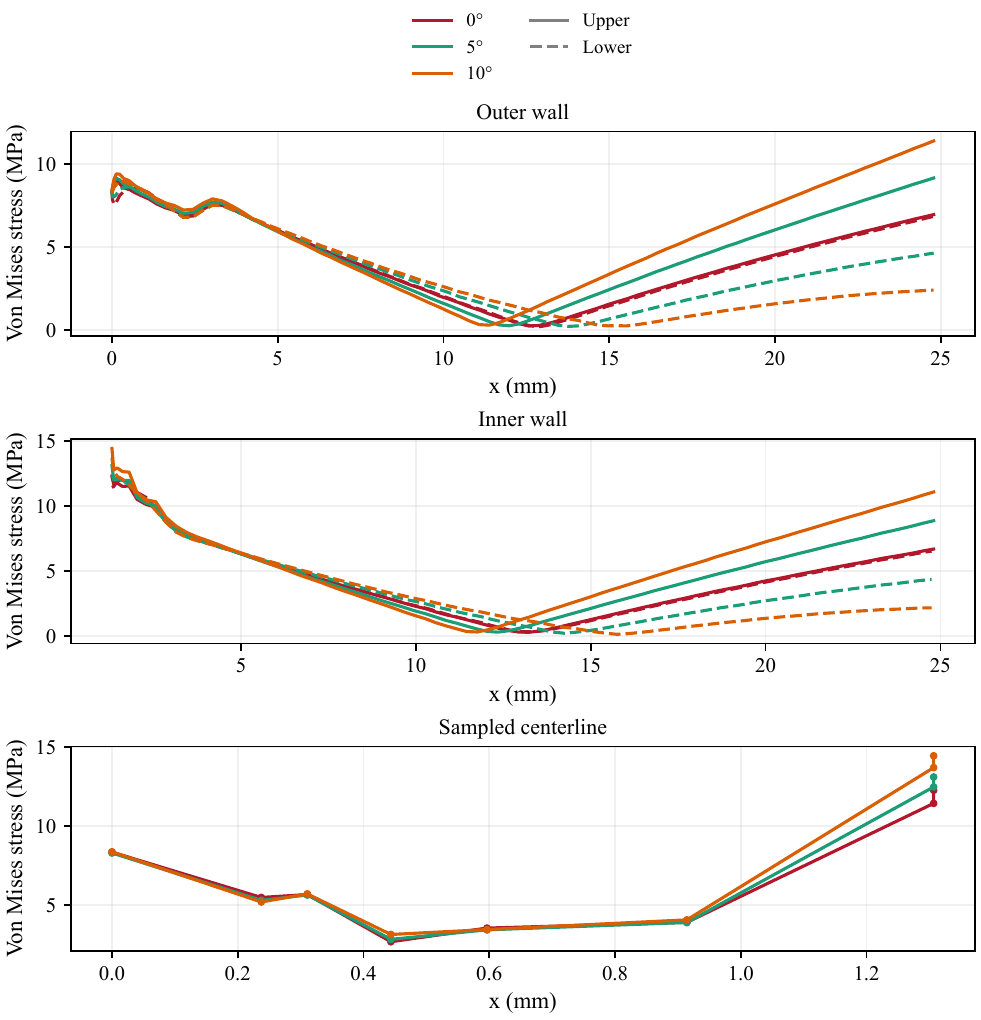}}
\caption{Equivalent-stress profiles along the outer wall, inner wall, and sampled centerline at Mach 7.}
\label{Fig27}
\end{figure}

The maximum von Mises stress at the fixed support increases from $836.5$ to $846.1$ and $859.3\,\mathrm{MPa}$ across the three angles. Farther downstream, the stresses along both wall paths are higher on the upper, leeward side at positive incidence (Fig.~\ref{Fig27}), even though that side is cooler (Fig.~\ref{Fig25}). Along the sampled through-tip centerline, the largest differences between the cases occur near the inner boundary.

\FloatBarrier
\subsubsection{Heat pipe operating limit indicators}
\begin{figure}[!htbp]
\centering
\includegraphics[width=0.9\linewidth]{\detokenize{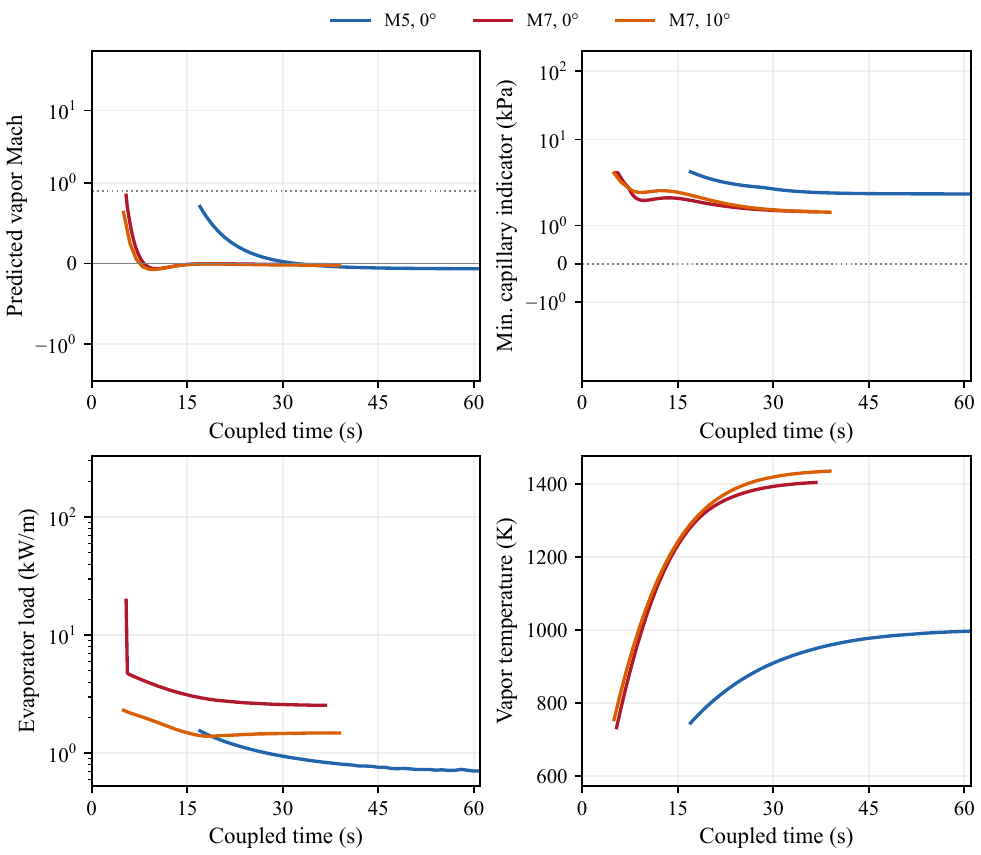}}
\caption{Operating histories for the nominal heatpipe at Mach 5 and Mach 7, including Mach 7 at $10^{\circ}$ angle of attack.}
\label{Fig28}
\end{figure}

 We evaluate the steady heat-pipe ROM along the transient solid-temperature history to obtain quasi-steady operating indicators. Fig.~\ref{Fig28} shows the nominal geometry at Mach~5 and Mach~7 at zero incidence, together with the Mach~7 case at $10^\circ$. As the vapor warms, the predicted vapor Mach number approaches zero, and both the capillary-pressure indicator and the evaporator load vary more slowly later in the histories. The operating indicators vary most rapidly shortly after the prescribed onset of heat transport. In the coupled simulations, transport is enabled when the maximum wall--wick interface temperature reaches the prescribed threshold of $750\,\mathrm{K}$. The early histories therefore describe a sequence of steady internal states driven by the changing solid temperature after activation.

Low vapor temperature helps explain the greater sonic demand during startup. For latent-heat-dominated transport,
\begin{equation}
M_v\sim\frac{Q_v}{\rho_v A_v h_{fg}a_v},
\label{eq:machscaling}
\end{equation}
where $Q_v$ is vapor-carried heat rate, $\rho_v$ vapor density, $A_v$ flow area, $h_{fg}$ latent heat, and $a_v$ sound speed. For a given vapor-carried heat rate, Eq.~\eqref{eq:machscaling} shows that a lower vapor density increases the vapor Mach number when the other factors are held fixed. The rise in saturation density as the pipe warms can therefore help explain the lower Mach-number estimates later in the histories. Low-density startup and sonic limitations are established features of high-temperature heatpipes~\cite{tournier1995hptam}. The histories, therefore, identify startup as a potentially critical transport condition, even though the later vapor-Mach predictions approach zero. A sudden increase in heating during flight could similarly raise transport demand before the heatpipe adjusts to a new operating state. The small negative vapor-Mach estimates near zero are nonphysical outputs of the surrogate. For the low-temperature input in Fig.~\ref{Fig7}, the steady model gives a maximum vapor Mach number of $1.25$, compared with $0.96$ from the ROM. The two estimates straddle unity, so early values close to the sonic limit warrant a check against the steady model.

\begin{figure}[!htbp]
\centering
\includegraphics[width=.9\linewidth]{\detokenize{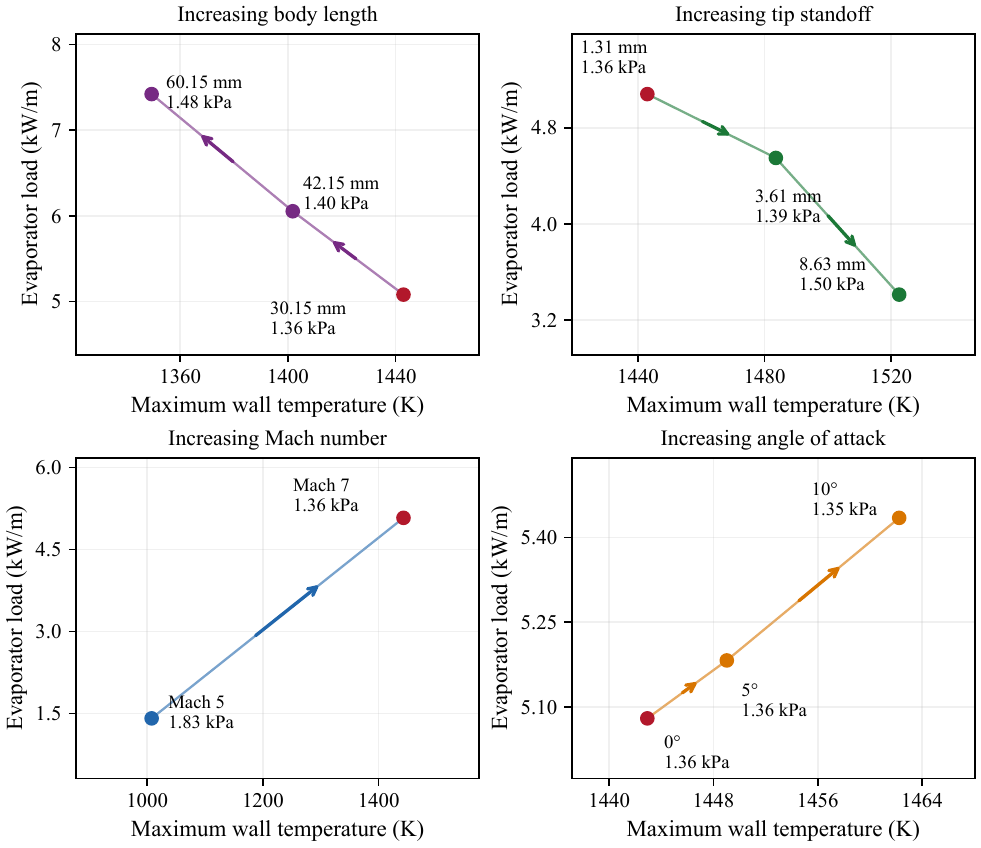}}
\caption{Thermal-transport tradeoffs separated by design change.}
\label{Fig29}
\end{figure}

Fig.~\ref{Fig29} summarizes the thermal-transport tradeoff across all eight heatpipe cases with the required thermal and operating data. Separate panels show the effects of increasing body length, tip standoff, Mach number, and angle of attack in the wall-temperature-evaporator-load plane. Arrows show the direction of each change. The minimum capillary-pressure indicator is also shown next to each point, and the nominal Mach 7 state is highlighted in red. The figure therefore distinguishes cooling achieved with greater transport from reduced heat transport associated with a hotter wall. For the nominal geometry at zero incidence, increasing the flight Mach number from 5 to 7 raises the peak wall temperature from $1008$ to $1443\,\mathrm{K}$ and the evaporator load from $1.41$ to $5.08\,\mathrm{kW\,m^{-1}}$. The evaporator load is the heat absorbed by the modeled pipe system per unit span at the operating point shown. Increasing body length lowers the wall maximum to 1402 and 1349 K but increases the load to approximately 6.05 and 7.42 kW/m. The longer designs therefore transport more heat while maintaining lower wall temperatures. Increasing standoff has the opposite tradeoff: the maximum rises to 1484 and 1523 K while the load decreases to approximately 4.55 and 3.41 kW/m. Reduced coupling to the hot nose lowers the heatpipe load but weakens thermal protection.

For the nominal Mach~7 geometry at $0^\circ$, $5^\circ$, and $10^\circ$ incidence, the evaporator loads are $5.08$, $5.18$, and $5.43\,\mathrm{kW\,m^{-1}}$, respectively. The corresponding minimum capillary-pressure indicators are $1.363$, $1.360$, and $1.352\,\mathrm{kPa}$. At zero incidence, the indicator decreases from $1.83$ to $1.36\,\mathrm{kPa}$ between Mach~5 and Mach~7. This means that the higher-Mach condition gives the larger change in this indicator. on the other nad, the growing temperature asymmetry in Fig.~\ref{Fig25} shows a modest increase in evaporator load and only a small change in the capillary-pressure indicator over the incidence range tested.

Extending the body and heat pipe raises the minimum capillary-pressure indicator from $1.363$ to $1.404$ and $1.475\,\mathrm{kPa}$ while increasing heat transport. Increasing tip standoff also raises the indicator, to $1.392$ and $1.496\,\mathrm{kPa}$, as the evaporator load falls and the nose becomes hotter. The indicator therefore needs to be read alongside the amount of heat carried and the resulting peak wall temperature.

 The longer heatpipe-equipped body is therefore a candidate for further assessment within the tested range: it transports more heat, lowers the maximum wall temperature, and retains a positive capillary-pressure indicator that increases with length. Relative to the nominal Mach~7 case, the $60.15\,\mathrm{mm}$ body transports about $46\%$ more heat and lowers the peak wall temperature by about $94\,\mathrm{K}$. Its minimum capillary-pressure indicator remains positive at the operating point shown. The same case gives about $78\%$ greater maximum displacement (Sec.~\ref{sec:diff_geometry}). Length selection must therefore balance cooling and the predicted operating indicators against deformation allowance and attachment constraints.

\subsubsection{Effect of heat pipe cooling on external aerodynamics}
The preceding results show that the heat pipe redistributes heat along the body, reducing the nose temperature while warming the downstream wall relative to the baseline. This redistribution also affects the aerodynamics because the wall-temperature profile $T_w(x)$ sets the thermal boundary condition for the hypersonic boundary layer. Changes in this profile can modify the near-wall density, viscosity, and sound speed, as well as the boundary-layer thickness and its displacement effect on the outer flow. Even with an unchanged physical geometry, a change in boundary-layer displacement can alter the effective shape seen by the outer flow. We therefore examine how the redistributed wall-temperature profile affects surface pressure, skin friction, and aerodynamic heating along the leading edge. For the nominal $30.15\,\mathrm{mm}$ body at Mach~7, we perform separate CFD calculations using the prescribed wall-temperature profiles from the baseline and heat pipe cases. Both prescribed-temperature calculations are continued until the flow residuals converge.

\begin{figure}[!htbp]
\centering
\includegraphics[width=0.9\linewidth]{\detokenize{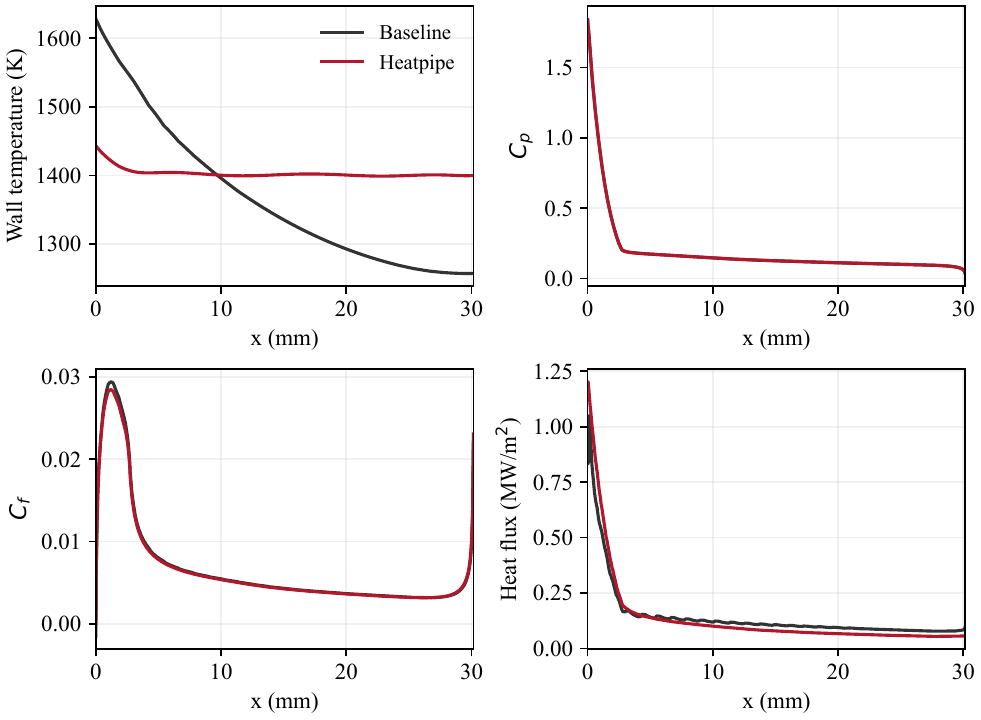}}
\caption{Prescribed wall-temperature profiles and corresponding pressure coefficient $C_p$, skin-friction coefficient $C_f$, and aerodynamic heat flux for the baseline and heat pipe cases at Mach~7 on the nominal $30.15\,\mathrm{mm}$ body. The aerodynamic heat flux excludes radiative heat rejection.}
\label{Fig30}
\end{figure}

Fig.~\ref{Fig30} shows that the aerodynamic response of in the surface-pressure and skin-friction distributions to heat pipe cooling is localized and secondary. The pressure coefficient is given by:
\begin{equation}
  C_p = \frac{p-p_{\infty}}{q_{\infty}}, \qquad
  q_{\infty} = \frac{1}{2}\rho_{\infty} U_{\infty}^{2} = 41022\,\mathrm{Pa},
\end{equation}
where $p$ is the local wall pressure, $p_\infty=1197\,\mathrm{Pa}$ is the freestream static pressure, and $\rho_\infty$ and $U_\infty$ are the freestream density and speed. The pressure distributions remain close, with a similar rapid decrease over the rounded nose and a similar variation along the flanks. At $x=25\,\mathrm{mm}$, $C_p$ increases from approximately $0.1002$ in the baseline case to $0.1008$ in the heat pipe case, a change of about $0.6\%$. The skin-friction change is more evident near the forward peak, where the maximum upper-wall coefficient decreases from approximately $0.02939$ to $0.02845$, a reduction of about $3.2\%$. At $x=25$ mm, $C_f$ decreases from approximately $0.00324$ to $0.00321$, a reduction of about $1\%$. Thus, the substantial thermal redistribution produces comparatively small changes in surface pressure and wall shear in these laminar calculations.

The skin-friction coefficient is related to the wall shear stress through
\begin{equation}
  \tau_w = \mu_w
  \left(\frac{\partial u_t}{\partial n}\right)_w,
  \qquad
  C_f = \frac{\tau_w}{q_\infty}.
\end{equation}
Where the wall is cooled, the local viscosity $\mu_w$ decreases, while the change in boundary-layer structure also modifies the wall-normal gradient of tangential velocity, $(\partial u_t/\partial n)_w$. The local wall tangent follows the surface polyline downstream from the nose, and $u_t$ is the velocity component along this tangent. The wall-normal coordinate $n$ increases from the wall into the fluid, consistent with the normal direction used in the force integration. The velocity gradient is evaluated at the stationary, no-slip wall. The change in $\tau_w$ therefore reflects the combined changes in wall viscosity and wall-normal velocity gradient and need not be uniform along the surface. The small pressure-coefficient differences are also consistent with a weak change in the outer-flow pressure field. The heat-flux profiles provide a complementary view of the thermal response. At $x=25\,\mathrm{mm}$, the aerodynamic heat flux into the wall decreases from approximately $82.7$ to $57.7\,\mathrm{kW\,m^{-2}}$, consistent with the warmer downstream wall in the heat pipe case. The maximum aerodynamic heat flux over both walls, however, increases from approximately $1.09$ to $1.23\,\mathrm{MW\,m^{-2}}$. A lower peak wall temperature can therefore coexist with greater local aerodynamic heating because the heat pipe carries absorbed energy away from the nose. These aerodynamic heat fluxes exclude radiative heat rejection and are distinct from the heat transported within the pipe.

The wall force integrals give a decrease in viscous drag per unit span from $17.03$ to $16.70\,\mathrm{N\,m^{-1}}$ (approximately $2\%$) and a smaller decrease in pressure drag from $337.18$ to $336.94\,\mathrm{N\,m^{-1}}$. The total drag per unit span decreases from $354.21$ to $353.64\,\mathrm{N\,m^{-1}}$, a reduction of approximately $0.16\%$. Pressure drag accounts for about $95\%$ of the total in both cases, limiting the effect of the viscous-drag reduction on total drag. The principal benefit of the heat pipe in this comparison remains the reduction in peak surface temperature and the redistribution of heat along the body, while the predicted changes in aerodynamic forces are comparatively small.

The heat pipes considered in the present computations are relatively short, and the prescribed-temperature aerodynamic comparison is limited to the nominal body. In longer, flight-relevant systems, thermal redistribution could extend over a larger fraction of the surface and have a more pronounced influence on boundary-layer stability and transition. For the configurations considered in prior hypersonic stability studies, wall cooling can stabilize first-mode disturbances while amplifying second-mode disturbances, whereas wall heating can weaken second-mode amplification and alter first-mode competitiveness~\cite{blackaby1993instability,roy2026,bitter2015stability,zhu2022transitional}.

Because heat pipe operation can produce both cooled and heated regions, its effect on boundary-layer stability and transition cannot be inferred from the thermal and structural fields alone. Future work should therefore examine stability, receptivity, and transition using the spatially varying wall-temperature profiles predicted by the coupled simulations.

Since transition strongly alters wall heat flux and skin friction, it can feed back on heat pipe operating margins. A redistribution pattern that appears favorable under laminar assumptions may become less favorable if it promotes earlier transition, increases turbulent heating, or increases downstream drag. Therefore, future heat pipe design studies should couple thermal-structural performance with transition-aware aerothermal modeling to jointly optimize heat pipe length, placement, and conductance in response to the external hypersonic environment.

\section{Conclusion}
\label{sec:conclusion}
In this study, we presented a two-stage, multi-fidelity methodology for evaluating heat-pipe-cooled hypersonic leading edges by linking analytical screening with coupled fluid--thermal--structural simulations. The analytical stage was able to identify combinations of flight conditions, geometry, and materials that satisfied the prescribed screening criteria. The coupled stage evaluated thermal feedback between the external flow and the solid, using a quasi-steady reduced-order model for internal heat transport and evaluating structural deformation without updating the flow geometry.

The analytical maps showed that the accepted operating regions depended on the prescribed working-fluid temperature ranges and wall-material limits, with capillary and vapor-flow criteria restricting specific parts of the sampled domain. Lithium extended the calculated operating region to higher temperatures and Mach numbers than sodium.

The coupled results showed that heat-pipe integration redistributed heat away from the leading-edge tip, reducing the peak wall temperature and flattening the axial temperature profile relative to the matched baselines without heat pipes. For the nominal Mach~7 case, the peak temperature decreased by approximately $185\,\mathrm{K}$, while the downstream wall temperature increased by about $140\,\mathrm{K}$ as heat was transported along the body. The higher operating temperatures at Mach~7 showed that the reduction in peak temperature must be considered alongside the remaining margin to the material temperature limit. Increasing incidence produced a greater temperature difference between the windward and leeward surfaces and greater transverse deformation, while the peak wall temperature and maximum displacement changed only modestly over the range studied.

The geometric comparisons identified a tradeoff between cooling performance and structural deformation. Increasing the body and heat pipe length reduced the maximum wall temperature and increased the heat transported by the system. At Mach~7, extending the body from $30.15$ to $60.15\,\mathrm{mm}$ lowered the maximum wall temperature by approximately $94\,\mathrm{K}$ and increased heat transport by approximately $46\%$. The minimum capillary-pressure indicator remained positive and increased with body length. For the longest body, however, the maximum displacement was approximately $78\%$ greater than in the nominal case. Increasing tip standoff reduced heat transport and raised the nose temperature, weakening thermal protection. Within the tested range, longer configurations therefore offer greater cooling when the available deformation allowance and attachment constraints permit them. The structural results also showed that heat pipe cooling can reduce leading-edge stress while increasing stress near the fixed support. A lower nose temperature therefore does not imply lower stress throughout the structure.

The quasi-steady heat-pipe histories gave their largest vapor-Mach indicators shortly after prescribed activation, with smaller values at later solid-temperature states. The capillary-pressure and transported-heat histories also varied more slowly at later times. These histories identify the period shortly after activation as a condition for further transient assessment, alongside the later thermal state. Rapid changes in flight heating may also warrant such an assessment, although these conditions were not simulated here. Resolving startup and maneuver responses requires an assessment of the transient internal heat-pipe dynamics; the present quasi-steady calculations do not establish those operating envelopes.

Beyond the thermal advantages, it is necessary to quantify the aerodynamic impact of thermal redistribution, since wall-temperature changes can modify wall shear stress, boundary-layer stability margins, and transition behavior. For the nominal Mach~7 configuration, the prescribed wall-temperature CFD comparison gave a reduction of approximately $3.2\%$ in the peak upper-wall skin-friction coefficient and about $2\%$ in viscous drag. Total drag decreased by only $0.16\%$, because pressure drag accounted for approximately $95\%$ of the total. These results show small predicted changes in aerodynamic forces under the laminar assumptions, while the effects on boundary-layer stability and transition remain to be assessed. More research is still needed to fully characterize the effects of heat pipes on boundary-layer transition and aerodynamic drag, enabling designs to be jointly optimized for thermal and aerodynamic performance.

The methodology presented here provides a practical basis for linking analytical screening with assessments of internal heat transport, structural response, and the aerodynamic effects of wall-temperature redistribution. Future work should extend the assessment to broader flight conditions and geometry--material combinations and refine the operating-limit maps and drag decomposition. Examining boundary-layer stability and transition under the predicted temperature profiles would support joint assessment of thermal protection and aerodynamic performance.

\section*{Appendix: Material and Working-Fluid Properties Used in the Study}
\label{app:map-properties}
This appendix summarizes the material inputs for the analytical design maps and the associated working-fluid property data.
\begin{table}[!htbp]
\centering
\caption{Material inputs and prescribed vapor-temperature search intervals for the analytical design maps \cite{kasen2013thermal}. Thermal conductivities are given in $\mathrm{W\,m^{-1}\,K^{-1}}$ and temperatures in $\mathrm{K}$. The quantity $T_{\mathrm{melt}}$ is the wall-temperature cutoff used in the screening calculation.}
\label{tab:app-materials}
\small
\setlength{\tabcolsep}{4pt}
\begin{tabular}{lrrrrrr}
\toprule
Map & $k_w$ & $k_s$ & $k_{\ell,\mathrm{ref}}$ & $k_{\mathrm{wick}}$ & $T_{\mathrm{melt}}$ & $T_V$ search interval\\
\midrule
IN718/sodium & 23.676868 & 70 & 50.4 & 50.988 & 1609 & 800--1250\\
IN718/lithium & 26.844694 & 70 & 50.0 & 50.600 & 1609 & 850--1900\\
C-103/lithium & 41.900000 & 41.9 & 50.0 & 49.757 & 2623 & 850--1900\\
TZM/lithium & 100.009926 & 100 & 50.0 & 51.500 & 2896 & 900--1900\\
\bottomrule
\end{tabular}
\end{table}

Here, $k_{\mathrm{wick},s}$ is the thermal conductivity of the solid wick matrix, and $k_{\ell,\mathrm{ref}}$ is the reference liquid conductivity. The effective wick conductivity is
\[
k_{\mathrm{wick}}
=
(1-\epsilon_{\mathrm{wick}})k_{\mathrm{wick},s}
+\epsilon_{\mathrm{wick}}k_{\ell,\mathrm{ref}},
\]
with wick porosity $\epsilon_{\mathrm{wick}}=0.97$.

\begin{table}[!htbp]
\centering
\caption{Common hydraulic, surface, and interfacial inputs, adapted from~\citeauthor{kasen2013thermal} \cite{kasen2013thermal}, together with the prescribed vapor-flow screening criterion.}
\label{tab:app-common}
\begin{tabularx}{\linewidth}{lX}
\toprule
Parameter & Prescribed value\\
\midrule
Wick porosity, $\epsilon_{\mathrm{wick}}$ & $0.97$\\
Wick permeability, $K$ & $7.74\times10^{-9}~\mathrm{m^2}$\\
Effective pore radius, $R_P$ &
$10\,\mu\mathrm{m}$ (design maps);
$100\,\mu\mathrm{m}$ (pore-radius sensitivity study)\\
Surface emissivity & $0.8$\\
Active interfacial fraction, $F$ & $0.05$\\
Accommodation coefficient, $c$ & $1.0$\\
Vapor-flow screening criterion & $M_{V,\max}\leq0.9$\\
Momentum correction factor, $\beta$ & $4/3$\\
Vapor friction--Reynolds product, $f_{\mathrm{Re},V}$ & $54$\\
\bottomrule
\end{tabularx}
\end{table}

\begin{table}[!htbp]
\centering
\caption{Working-fluid model constants and temperature grids used to tabulate the fluid properties \cite{kasen2013thermal,brennan1979heat}.}
\label{tab:app-fluid-constants}
\begin{tabular}{lcc}
\toprule
Parameter & Sodium & Lithium\\
\midrule
Molar mass, $M$ ($\mathrm{kg\,mol^{-1}}$) & $0.023$ & $0.00694$\\
Vapor heat-capacity ratio, $\gamma_V$ & $1.6$ & $5/3$\\
Minimum tabulated temperature (K) & $750.15$ & $800$\\
Maximum tabulated temperature (K) & $1300.15$ & $1970$\\
Temperature increment (K) & $50$ & $10$\\
Number of tabulated temperature points & $12$ & $118$\\
\bottomrule
\end{tabular}
\end{table}

The vapor-temperature search intervals in Table~\ref{tab:app-materials} are distinct from the full property-data ranges listed in Table~\ref{tab:app-fluid-constants}. The search intervals specify the temperatures considered in the analytical design maps.

In the property tables below, $h_{fg}$ denotes the latent heat of vaporization, represented by $\lambda$ in the heat-pipe equations. Subscripts $\ell$ and $v$ identify liquid and vapor properties, respectively, and $\sigma$ denotes the liquid--vapor surface tension $\sigma_{LV}$.

\begin{table}[!htbp]
\centering
\caption{Sodium latent heat of vaporization, liquid and vapor densities, and saturation pressure \cite{kasen2013thermal}. Values are reported with up to six significant figures. }
\label{tab:app-na-thermo}
\small
\setlength{\tabcolsep}{4pt}
\begin{tabular}{rrrrr}
\toprule
$T$ & $h_{fg}$ & $\rho_\ell$ & $\rho_{v,\mathrm{tab}}$ & $p_{\mathrm{sat}}$\\
(K) & ($\mathrm{J\,kg^{-1}}$) & ($\mathrm{kg\,m^{-3}}$) & ($\mathrm{kg\,m^{-3}}$) & (Pa)\\
\midrule
$750.15$ & $4.25808\times10^{6}$ & $837.3$ & $0.001307$ & $343$\\
$800.15$ & $4.21333\times10^{6}$ & $825.1$ & $0.003419$ & $949$\\
$850.15$ & $4.16770\times10^{6}$ & $813.1$ & $0.007968$ & $2330$\\
$900.15$ & $4.12120\times10^{6}$ & $801.2$ & $0.01683$ & $5150$\\
$950.15$ & $4.07427\times10^{6}$ & $789.5$ & $0.03278$ & $1.05000\times10^{4}$\\
$1000.15$ & $4.02604\times10^{6}$ & $777.8$ & $0.05959$ & $1.99000\times10^{4}$\\
$1050.15$ & $3.97693\times10^{6}$ & $766.1$ & $0.102$ & $3.54000\times10^{4}$\\
$1100.15$ & $3.92653\times10^{6}$ & $754.5$ & $0.166$ & $5.96000\times10^{4}$\\
$1150.15$ & $3.87569\times10^{6}$ & $742.8$ & $0.2624$ & $9.61000\times10^{4}$\\
$1200.15$ & $3.82311\times10^{6}$ & $730.9$ & $0.3909$ & $1.50000\times10^{5}$\\
$1250.15$ & $3.76966\times10^{6}$ & $719$ & $0.5652$ & $2.24000\times10^{5}$\\
$1300.15$ & $3.71490\times10^{6}$ & $706.8$ & $0.7844$ & $3.22000\times10^{5}$\\
\bottomrule
\end{tabular}
\end{table}

\begin{table}[!htbp]
\centering
\caption{Sodium liquid thermal conductivity, liquid and vapor dynamic viscosities, surface tension, and tabulated vapor sound speed~\cite{kasen2013thermal}.}
\label{tab:app-na-transport}
\small
\setlength{\tabcolsep}{4pt}
\begin{tabular}{rrrrrr}
\toprule
$T$ & $k_\ell$ & $\mu_\ell$ & $\mu_v$ & $\sigma$ & $a_{\mathrm{tab}}$\\
(K) & ($\mathrm{W\,m^{-1}K^{-1}}$) & ($\mathrm{Pa\,s}$) & ($\mathrm{Pa\,s}$) & ($\mathrm{N\,m^{-1}}$) & ($\mathrm{m\,s^{-1}}$)\\
\midrule
$750.15$ & $66$ & $2.44000\times10^{-4}$ & $1.56500\times10^{-5}$ & $0.1533$ & $587.1$\\
$800.15$ & $63.4$ & $2.27000\times10^{-4}$ & $1.59900\times10^{-5}$ & $0.1483$ & $603.4$\\
$850.15$ & $61.05$ & $2.13000\times10^{-4}$ & $1.62700\times10^{-5}$ & $0.1433$ & $619.5$\\
$900.15$ & $58.7$ & $2.01000\times10^{-4}$ & $1.65200\times10^{-5}$ & $0.1383$ & $635.3$\\
$950.15$ & $56.55$ & $1.90000\times10^{-4}$ & $1.67400\times10^{-5}$ & $0.1334$ & $650.8$\\
$1000.15$ & $54.4$ & $1.81000\times10^{-4}$ & $1.69400\times10^{-5}$ & $0.1285$ & $666$\\
$1050.15$ & $52.4$ & $1.73000\times10^{-4}$ & $1.71300\times10^{-5}$ & $0.1236$ & $680.9$\\
$1100.15$ & $50.4$ & $1.66000\times10^{-4}$ & $1.73200\times10^{-5}$ & $0.1187$ & $695.6$\\
$1150.15$ & $48.6$ & $1.59000\times10^{-4}$ & $1.75100\times10^{-5}$ & $0.1139$ & $710$\\
$1200.15$ & $46.8$ & $1.53000\times10^{-4}$ & $1.77100\times10^{-5}$ & $0.1091$ & $724.1$\\
$1250.15$ & $45.2$ & $1.48000\times10^{-4}$ & $1.79200\times10^{-5}$ & $0.1044$ & $738$\\
$1300.15$ & $43.5$ & $1.43000\times10^{-4}$ & $1.81400\times10^{-5}$ & $0.09968$ & $752.2$\\
\bottomrule
\end{tabular}
\end{table}
\clearpage
\begin{table}[!htbp]
\centering
\caption{Lithium latent heat of vaporization, liquid and vapor densities, and saturation pressure at selected temperatures, evaluated from the NASA handbook coefficients \cite{brennan1979heat}. The same property dataset is used for all three lithium design maps.}
\label{tab:app-li-thermo}
\small
\setlength{\tabcolsep}{4pt}
\begin{tabular}{rrrrr}
\toprule
$T$ & $h_{fg}$ & $\rho_\ell$ & $\rho_{v,\mathrm{tab}}$ & $p_{\mathrm{sat}}$\\
(K) & ($\mathrm{J\,kg^{-1}}$) & ($\mathrm{kg\,m^{-3}}$) & ($\mathrm{kg\,m^{-3}}$) & (Pa)\\
\midrule
$800$ & $2.19858\times10^{7}$ & $482.928$ & $1.00502\times10^{-6}$ & $0.971724$\\
$850$ & $2.18688\times10^{7}$ & $477.868$ & $3.78867\times10^{-6}$ & $3.88732$\\
$900$ & $2.17425\times10^{7}$ & $472.802$ & $1.21252\times10^{-5}$ & $13.1472$\\
$1000$ & $2.14646\times10^{7}$ & $462.634$ & $8.41087\times10^{-5}$ & $100.705$\\
$1100$ & $2.11570\times10^{7}$ & $452.402$ & $3.96939\times10^{-4}$ & $518.092$\\
$1200$ & $2.08257\times10^{7}$ & $442.113$ & $0.00143549$ & $2021.36$\\
$1300$ & $2.04774\times10^{7}$ & $431.795$ & $0.00430241$ & $6483.41$\\
$1400$ & $2.01190\times10^{7}$ & $421.483$ & $0.0111963$ & $1.79464\times10^{4}$\\
$1500$ & $1.97577\times10^{7}$ & $411.217$ & $0.0258993$ & $4.39593\times10^{4}$\\
$1600$ & $1.94003\times10^{7}$ & $401.031$ & $0.0537455$ & $9.62643\times10^{4}$\\
$1700$ & $1.90535\times10^{7}$ & $390.941$ & $0.100418$ & $1.89219\times10^{5}$\\
$1800$ & $1.87232\times10^{7}$ & $380.944$ & $0.170089$ & $3.36007\times10^{5}$\\
$1900$ & $1.84145\times10^{7}$ & $371.003$ & $0.266136$ & $5.48562\times10^{5}$\\
$1970$ & $1.82133\times10^{7}$ & $364.038$ & $0.354354$ & $7.49416\times10^{5}$\\
\bottomrule
\end{tabular}
\end{table}

\begin{table}[!htbp]
\centering
\caption{Lithium liquid thermal conductivity, liquid and vapor dynamic viscosities, and surface tension at selected temperatures, evaluated from the NASA handbook coefficients \cite{brennan1979heat}, together with the tabulated vapor sound speed.}
\label{tab:app-li-transport}
\small
\setlength{\tabcolsep}{4pt}
\begin{tabular}{rrrrrr}
\toprule
$T$ & $k_\ell$ & $\mu_\ell$ & $\mu_v$ & $\sigma$ & $a_{\mathrm{tab}}$\\
(K) & ($\mathrm{W\,m^{-1}K^{-1}}$) & ($\mathrm{Pa\,s}$) & ($\mathrm{Pa\,s}$) & ($\mathrm{N\,m^{-1}}$) & ($\mathrm{m\,s^{-1}}$)\\
\midrule
$800$ & $54.1203$ & $3.09389\times10^{-4}$ & $1.21800\times10^{-5}$ & $0.3346$ & $1263.88$\\
$850$ & $55.6872$ & $2.89992\times10^{-4}$ & $1.26828\times10^{-5}$ & $0.3272$ & $1302.78$\\
$900$ & $57.1972$ & $2.73420\times10^{-4}$ & $1.31798\times10^{-5}$ & $0.3198$ & $1340.55$\\
$1000$ & $60.0111$ & $2.46640\times10^{-4}$ & $1.41442\times10^{-5}$ & $0.305$ & $1413.06$\\
$1100$ & $62.5094$ & $2.25663\times10^{-4}$ & $1.50598\times10^{-5}$ & $0.2902$ & $1482.03$\\
$1200$ & $64.6651$ & $2.08277\times10^{-4}$ & $1.59279\times10^{-5}$ & $0.2754$ & $1547.93$\\
$1300$ & $66.4711$ & $1.93205\times10^{-4}$ & $1.67604\times10^{-5}$ & $0.2606$ & $1611.14$\\
$1400$ & $67.9347$ & $1.79869\times10^{-4}$ & $1.75754\times10^{-5}$ & $0.2458$ & $1671.96$\\
$1500$ & $69.0719$ & $1.68157\times10^{-4}$ & $1.83930\times10^{-5}$ & $0.231$ & $1730.64$\\
$1600$ & $69.9022$ & $1.58183\times10^{-4}$ & $1.92306\times10^{-5}$ & $0.2162$ & $1787.4$\\
$1700$ & $70.4429$ & $1.50057\times10^{-4}$ & $2.00993\times10^{-5}$ & $0.2014$ & $1842.41$\\
$1800$ & $70.7033$ & $1.43643\times10^{-4}$ & $2.09987\times10^{-5}$ & $0.1866$ & $1895.82$\\
$1900$ & $70.6796$ & $1.38326\times10^{-4}$ & $2.19132\times10^{-5}$ & $0.1718$ & $1947.77$\\
$1970$ & $70.4828$ & $1.34583\times10^{-4}$ & $2.25443\times10^{-5}$ & $0.16144$ & $1983.33$\\
\bottomrule
\end{tabular}
\end{table}

\section*{Acknowledgments}

This study is funded by the National Science Foundation (NSF) under Award No. 2341192. The authors also acknowledge the support of the Research Computing Center at Florida State University and NSF ACCESS grant No. MCH250066 for providing the necessary resources to conduct the research reported in this paper.

\end{document}